\documentclass[lettersize,journal]{IEEEtran}
\usepackage{amsmath,amsfonts,amssymb}
\usepackage{algorithmic}
\usepackage{algorithm}
\usepackage{array}
\usepackage[caption=false,font=normalsize,labelfont=sf,textfont=sf]{subfig}
\usepackage{textcomp}
\usepackage{stfloats}
\usepackage{url}
\usepackage{verbatim}
\usepackage{graphicx}
\usepackage{csquotes}
\usepackage{cite}
\usepackage{orcidlink}
\usepackage{tikz}
\usepackage{amsmath}
\usepackage{booktabs}
\usepackage{cuted}
\usepackage{caption}
\usepackage{tikz}
\usetikzlibrary{arrows.meta,positioning,fit,shapes.geometric,backgrounds,calc}
\definecolor{kDisc}{HTML}{D5E8F8}
\definecolor{kVuln}{HTML}{FCE2C9}
\definecolor{kComp}{HTML}{DDEDD3}
\definecolor{kRisk}{HTML}{F2F2F2}
\definecolor{kEdge}{HTML}{6D7276}
\definecolor{kThin}{HTML}{B0B2B3}
\definecolor{kLine}{HTML}{4A4A4A}
\definecolor{kScope}{HTML}{C9C9C9}
\tikzset{
  ar/.style={-{Stealth[length=3.5pt,width=3pt]}, line width=0.6pt, draw=kLine},
  fb/.style={ar, dashed},
  sw/.style={ar, densely dotted, line width=0.8pt},
  stp/.style={draw=kThin, fill=white, rounded corners=1.5pt, align=center,
               font=\scriptsize, text width=14mm, minimum height=8mm, inner sep=1pt},
  stage/.style={draw=kEdge, rounded corners=1.5pt, align=center,
                font=\scriptsize\bfseries, text width=14mm, minimum height=8mm,
                inner sep=1pt},
  state/.style={draw=kLine, line width=0.9pt, fill=kRisk, rounded corners=1.5pt,
                align=center, font=\scriptsize, text width=14mm,
                minimum height=8mm, inner sep=1pt},
  src/.style={draw=kThin, fill=white, rounded corners=1pt, align=center,
              font=\scriptsize, text width=14mm, minimum height=5.6mm, inner sep=0.5pt},
  lbl/.style={font=\scriptsize, align=center},
  gn/.style={circle, draw=kLine, line width=0.5pt, fill=white, minimum size=4.6mm,
             inner sep=0pt, font=\scriptsize},
  insc/.style={fill=kScope},
  subj/.style={line width=1.4pt},
  ge/.style={-{Stealth[length=2.5pt,width=2.4pt]}, line width=0.5pt, draw=kLine},
  cell/.style={draw=kEdge, minimum size=4.2mm, inner sep=0pt, font=\scriptsize\bfseries},
  off/.style={draw=kThin, densely dotted, fill=white, text=black!35,
              font=\scriptsize},
}
\usetikzlibrary{shapes.geometric, arrows.meta, positioning, fit, backgrounds}
\begin{document}

\title{A Knowledge-Based Framework for Topology-Aware Security Assurance in Mobile Networks}

\author{%
\parbox{\textwidth}{\centering

{\rmfamily
\fontsize{11}{14}\selectfont
Jana Elfeky\textsuperscript{1}\,\orcidlink{0009-0004-8863-6333}
\hspace{0.5em}
Muhammad M. Sayed\textsuperscript{1},\orcidlink{0009-0005-3921-8730}
\hspace{0.5em}
Heba Osama\textsuperscript{1}\,\orcidlink{0000-0003-4550-9356}
\hspace{0.5em}
Ahmed Saafan\textsuperscript{1}\,\orcidlink{0009-0000-7927-2292}
\hspace{0.5em}
Mohamed Elhamahmy\textsuperscript{2}\,\orcidlink{0000-0003-4068-1966}
\par}

\vspace{8pt}

{\footnotesize
\textsuperscript{1}Cyshield Company, Cairo, Egypt\\[3pt]
\textsuperscript{2}Faculty of Computers and Information Technology,
Arab Academy for Science, Technology and Maritime Transport,
Cairo, Egypt
\par}

\vspace{8pt}

{\scriptsize
\begin{tabular}{@{}cc@{}}
\href{mailto:jana.elfeky@cyshield.com}
{jana.elfeky@cyshield.com}
&
\href{mailto:muhammed.abdelbadea@cyshield.com}
{muhammed.abdelbadea@cyshield.com}
\\[3pt]
\href{mailto:heba.osama@cyshield.com}
{heba.osama@cyshield.com}
&
\href{mailto:ahmed.saafan@cyshield.com}
{ahmed.saafan@cyshield.com}
\\[3pt]
\multicolumn{2}{c}{
\href{mailto:mohamed.elhamahmy@adj.aast.edu}
{mohamed.elhamahmy@adj.aast.edu}
}
\end{tabular}
\par}

}
}

\maketitle

\begin{abstract}
Modern mobile networks span multiple generations,
network domains, and signaling protocols, making
asset discovery and security assurance increasingly
challenging. This paper presents a knowledge-based
framework integrating telecom asset discovery,
security control assessment, topology-aware risk
analysis, and deterministic remediation through
a shared knowledge base. Network probing, service
fingerprinting, and telecom signaling observations
are combined using first-order logic (FOL) to
classify network assets and identify their
communication relationships. Infrastructure
vulnerabilities and signaling test results inform
local risk scores, while graph reachability and
interface coupling are used to estimate potential
downstream impact. The framework also maps
identified security findings to remediation and
verification procedures.

Evaluation on a controlled interconnect testbed
detected all 18 network function instances and
correctly classified 14, resolving seven of nine
reference roles with a classification precision
of 1.00 and a macro-F1 score of 0.778.
The classifier abstained from assigning roles to
the remaining four instances due to insufficient
distinguishing evidence. All 39 baseline
executions of 13 security control test cases
produced conclusive verdicts.
An analytical comparison of reassessment
strategies illustrated the potential reduction
in unnecessary probing through impact scoping
and stage binding.
\end{abstract}


\section{Introduction}
\label{sec:introduction}

Mobile networks span core, radio access, and interconnect domains across second-generation (2G), third-generation (3G), fourth-generation (4G) Long Term Evolution (LTE), and fifth-generation (5G) New Radio (NR) systems. Their heterogeneous interfaces use Signaling System No.\ 7 (SS7), Diameter, the GPRS Tunnelling Protocol (GTP), the Stream Control Transmission Protocol (SCTP), and Hypertext Transfer Protocol version 2 (HTTP/2)~\cite{3gpp_ts23002,3gpp_ts29002,3gpp_ts29272,3gpp_ts29060,rfc9260,rfc9113}. As assets are provisioned or reconfigured, Security Operations Centers (SOCs) using conventional Information Technology (IT) monitoring may rely on incomplete inventories. An exposed Diameter interface on a Mobility Management Entity (MME), for example, may be evaluated without considering its communication relationships or the potential impact on connected assets~\cite{3gpp_ts23002}.

Attack Surface Management (ASM) identifies hosts, services, and exposed interfaces~\cite{everson_survey_2024}, whereas telecom security analyses often focus on particular protocols, interfaces, or network functions~\cite{wang_asm_telecom_2024,patil_5g_control_plane_2024}. Consequently, asset identities, topology, vulnerability findings, and requirements associated with individual protocols may remain disconnected across network generations. This fragmentation is particularly relevant to legacy and virtualized deployments~\cite{gsma_security_landscape_2025}, where signaling threats differ across protocols~\cite{itu_q3066} and the impact of a weakness depends on network relationships~\cite{patil_5g_control_plane_2024}.

This paper presents a framework that uses network topology and security knowledge to support security assurance in mobile networks. It combines network probing, service fingerprinting, and telecom application observations in a shared graph of assets, interfaces, interactions, vulnerabilities, and applicable security controls. First-order logic (FOL), a symbolic Artificial Intelligence (AI) technique, supports asset classification, control applicability, and reachability inference without a trained classification model. Infrastructure scanning and testing of telecom interfaces identify security findings. Severity, exploitation evidence, and signaling test outcomes contribute to local risk scores, while graph relationships and interface coupling support downstream impact estimation. Deterministic rules map findings to remediation and verification procedures. Changes to the network, its configuration, and threat information trigger reassessment of affected assets, complemented by periodic full assessments for unreported changes. Decisions remain traceable to the observations, rules, and evidence supporting them, and the knowledge base can accommodate new security requirements and network technologies.

The main contributions are:
\begin{itemize}
    \item A unified graph representation of heterogeneous
    telecom assets, interfaces, interactions, vulnerabilities,
    and applicable security controls.

    \item An evidence-based asset discovery and classification
    approach using FOL rules to corroborate observations
    across interfaces and protocols, with abstention when
    sufficient distinguishing evidence is unavailable.

    \item A topology-aware risk assessment approach in which
    potential downstream impact is constrained by interface
    coupling and graph reachability rather than connectivity
    alone.

    \item A standards-informed security control assessment
    approach that identifies applicable requirements,
    evaluates their enforcement, and links observed deviations
    to risk assessment and deterministic remediation.

    \item An event-driven reassessment mechanism that combines
    impact scoping and stage binding to limit unnecessary
    probing, complemented by periodic assessments of
    unreported changes.
\end{itemize}

Section~\ref{sec:related_work} reviews related approaches.
Sections~\ref{sec:methodology}--\ref{sec:remediation_event_driven}
describe the framework architecture, security control
assessment, risk assessment, remediation, and reassessment
mechanisms. Section~\ref{sec:evaluation} presents the
evaluation methodology, Section~\ref{sec:results} reports
the results, and Section~\ref{subsec:eval-limitations}
discusses the findings and limitations.
Section~\ref{sec:conclusion} concludes the paper.

\section{Related Work}
\label{sec:related_work}

Relevant research covers telecom signaling security, attack surface management, security graph modeling and reasoning, and contextual vulnerability assessment and remediation. These areas motivate the framework's integration of protocol evidence, topology, security controls, and reassessment.

\subsection{Cross-Protocol Signaling Security in Telecom Networks}

Telecom signaling security has largely been examined at the protocol level, although mobile networks combine SS7, Diameter, Session Initiation Protocol (SIP), and GTP across generations. ITU-T Q.3066 addresses threats across these protocols~\cite{itu_q3066}. Industry reporting identifies persistent exposure and monitoring gaps across protocols~\cite{p1security_landscape_2025}, while a 2026 Citizen Lab investigation documents subscriber tracking through signaling~\cite{citizenlab_badconnection_2026}.

Macedo and Campista~\cite{macedo_ss7_real_traffic_2023} identify thousands of daily SS7 threats in an operator's traffic, concentrated among specific sources and targets. Ullah et al.~\cite{ullah_ss7_survey_2020} examine SS7 weaknesses and compare machine learning with filtering based on rules, and Guo et al.~\cite{guo_ss7_deep_learning_2023} evaluate deep learning for SS7 attack detection. Kim~\cite{kim_5g_core_attack_classification_2020} classifies attacks on 5G core protocols, while related studies consider vulnerabilities in the 5G control and user planes~\cite{aiello_5g_vulnerabilities_2026} and mitigation across core and radio networks using software-defined networking, network function virtualization, and service-based architectures~\cite{sharma_5g_threat_mitigation_2021}.

These works emphasize threats, classification, and detection. In contrast, the proposed framework uses observations such as SCTP handshakes, Diameter Capabilities-Exchange-Requests (CERs), and GTP Echo responses to corroborate asset identities across interfaces and construct the topology used for subsequent security assessment.

\subsection{Attack Surface Management Applied to Telecom Infrastructure}

Conventional ASM identifies exposed hosts, ports, services, versions, and operating systems, as surveyed by Everson and Cheng~\cite{everson_survey_2024}. Husak and Sadlek~\cite{husak_asm_2025} discuss the difficulty of maintaining an accurate attack surface as environments change. Telecom signaling interfaces require further evidence beyond conventional host scanning, Wang et al.~\cite{wang_asm_telecom_2024} examine ASM techniques and operator strategies in space-air-ground integrated networks. Moon and Nam~\cite{moon_telescope_2025}
propose TELEscope, a discovery-driven security
assessment framework for 5G core networks.
Network functions and their exposed services
are identified using operational logs,
configuration files, and queries to the
Network Repository Function (NRF).
The collected information is used to configure
and execute deployment-specific security tests.

The proposed framework combines network and service discovery with telecom application observations and explicit FOL evidence conditions for identifying network functions across interfaces such as S1-MME, S6a, N2, and N4.

\subsection{Graph-Based Security Modeling and Reasoning}

Graph methods capture network communication and security dependencies. PROV5GC~\cite{pacherkar_prov5gc_2024} uses provenance graphs from network-function logs to infer call flows and detect confidentiality, integrity, and availability attacks in the 5G core. 5G-LATTE~\cite{kumar_5glatte_2023} models host and container access to detect lateral movement between network slices, while Tang et al.~\cite{tang_systematic_2022} review the underlying network functions and interfaces. For vulnerability analysis, Munoz-Gonzalez et al.~\cite{munoz-gonzalez_attack_graphs_2017} use belief propagation on Bayesian attack graphs to estimate compromise probabilities, while Wang et al.~\cite{wang_hin_vuln_risk_2020} prioritize vulnerabilities through heterogeneous information networks using exploitability, impact, and asset importance.

Knowledge graphs have also been surveyed for anomaly detection~\cite{tailhardat_kg_anomaly_survey_2026}. Yilmaz et al.~\cite{yilmaz_gnn_anomaly_2026} compare graph neural networks representing IP addresses and communication flows, and other graph-learning studies investigate lateral movement~\cite{rabbani_lateral_movement_2024,fang_lmtracker_2022}. Wu et al.~\cite{wu_ontocsd_2024} use ontological reasoning to link attacks, vulnerabilities, security states, and defenses, while Alharbi et al.~\cite{alharbi_ckg_2025} infer relationships from cybersecurity knowledge graphs.

Logical attack graphs already infer attack relationships
from vulnerability and connectivity facts, as demonstrated
by MulVAL-style reasoning~\cite{ou_scalable_2006}.
Saha~\cite{saha_incremental_attack_graphs_2008}
extends MulVAL with a more expressive logical
representation and an incremental algorithm
for recomputing attack graphs in response to
changes in input parameters, supporting analysis
of changes to host and network configurations.
Bayesian attack graphs likewise support probabilistic
compromise analysis~\cite{munoz-gonzalez_attack_graphs_2017}. Unlike attack detection using graphs in PROV5GC~\cite{pacherkar_prov5gc_2024} and 5G-LATTE~\cite{kumar_5glatte_2023}, the proposed framework links probing of telecom interfaces and symbolic asset classification to vulnerability findings, control testing, risk propagation constrained by interface characteristics, and remediation in a shared knowledge base.

\subsection{Contextual Vulnerability Assessment and Remediation Prioritization}

Contextual assessment extends beyond vulnerability severity. Elder et al.~\cite{elder_exploitability_2024} review software exploitability estimation, while Herttuainen et al.~\cite{herttuainen_service-centric_2026} combine attack graphs and communication topology to propagate exploitability and impact across services for vulnerability mitigation. Al Ishtiaq et al.~\cite{al_ishtiaq_hermes_2024} automatically generate formal models of cellular specifications to identify security weaknesses and deviations in 4G and 5G Non-Access Stratum (NAS) and 5G Radio Resource Control (RRC) protocols. The proposed framework instead tests deployed telecom interfaces against applicable requirements and uses observed deviations in contextual risk analysis. Mancini et al.~\cite{mancini_scasdk_2025} present ScasDK, a security assurance testing framework that employs programmable proxies between network functions in virtualized 5G core networks. The framework supports 3GPP Security Assurance Specification (SCAS) tests and custom security tests within a DevSecOps pipeline and is evaluated on three open-source 5G core implementations.

Shimizu and Hashimoto~\cite{shimizu_vmc_2026} combine Known Exploited Vulnerabilities (KEV), the Exploit Prediction Scoring System (EPSS), and the Common Vulnerability Scoring System (CVSS) for prioritization, and Agyei et al.~\cite{agyei_explainable_prioritization_2026} also consider asset criticality. Polonio et al.~\cite{polonio_automated_vuln_2025} integrate software-defined networking (SDN) and Security Orchestration, Automation, and Response (SOAR) for detection, prioritization, and mitigation, evaluated through emulation and hardware experiments. Tita et al.~\cite{tita_topology_aware_prioritization_2026} use attack graphs derived from infrastructure-as-code for topology-aware prioritization. The proposed framework assesses deployed interfaces using
controls informed by GSMA FS.19 and FS.20~\cite{gsma_fs19,gsma_fs20}, mapping deviations to deterministic recommendations linked to supporting evidence and verification.

Operational research highlights human--automation issues in Security Operations Centers (SOCs), including automation bias and alert overload~\cite{tilbury_humans_automation_2024}. Orsos et al.~\cite{orsos_5g_soc_2025} describe 5G SOC monitoring and incident handling. Integration with SOC platforms remains outside the present scope. Rather than claiming established techniques as separate novelties, this work integrates discovery based on protocol evidence, explicit logical inference, and findings derived from standards through two mechanisms. The first
constrains potential risk propagation based on interface
coupling, extending beyond severity and connectivity
~\cite{herttuainen_service-centric_2026,tita_topology_aware_prioritization_2026}.
The second uses event-driven impact scoping to update
affected nodes and their dependencies, while periodic
sweeps capture otherwise unreported changes.

Table~\ref{tab:related-work-comparison} summarizes
the scope and characteristics of selected approaches
related to the proposed framework.

\begin{table*}[!b]
\centering
\caption{Comparison of related security assessment approaches.}
\label{tab:related-work-comparison}
\footnotesize
\setlength{\tabcolsep}{3pt}
\renewcommand{\arraystretch}{1.2}

\begin{tabular}{@{}
>{\raggedright\arraybackslash}p{0.16\textwidth}
>{\raggedright\arraybackslash}p{0.20\textwidth}
>{\raggedright\arraybackslash}p{0.17\textwidth}
>{\raggedright\arraybackslash}p{0.20\textwidth}
>{\raggedright\arraybackslash}p{0.20\textwidth}
@{}}
\toprule
\textbf{Work} &
\textbf{Main input} &
\textbf{Network scope} &
\textbf{Security assessment} &
\textbf{Change handling} \\
\midrule

ScasDK (2025)~\cite{mancini_scasdk_2025} &
Proxied network function traffic &
5G core networks &
SCAS-based and custom testing (17 test cases) &
Online testing and DevSecOps integration \\

TELEscope (2025)~\cite{moon_telescope_2025} &
Logs, configurations, and active requests &
5G core control plane &
7 scenarios (2 discovery and 5 security testing) &
Discovery-driven test configuration \\

PROV5GC (2024)~\cite{pacherkar_prov5gc_2024} &
Network function communication logs &
5G core networks &
Attack detection and attribution &
Log-driven analysis \\

Saha (2008)~\cite{saha_incremental_attack_graphs_2008} &
Host and network configuration facts &
Enterprise networks &
Logical attack graph-based vulnerability analysis &
Incremental attack graph recomputation \\

Shimizu and Hashimoto (2026)~\cite{shimizu_vmc_2026} &
CVSS, EPSS, and KEV &
Non-telecom-specific &
Vulnerability prioritization &
Network reassessment not reported \\

\midrule

\textbf{This work} &
Probing, asset inventory, and security findings &
Multi-generation framework design &
FS.19 and FS.20 security control testing
(13 test cases) &
Event-driven reassessment and periodic sweeps \\

\bottomrule
\end{tabular}
\end{table*}

\section{Framework Architecture and Security Evidence}
\label{sec:methodology}

\begin{figure*}[!ht]
    \centering
    \includegraphics[width=1\linewidth]{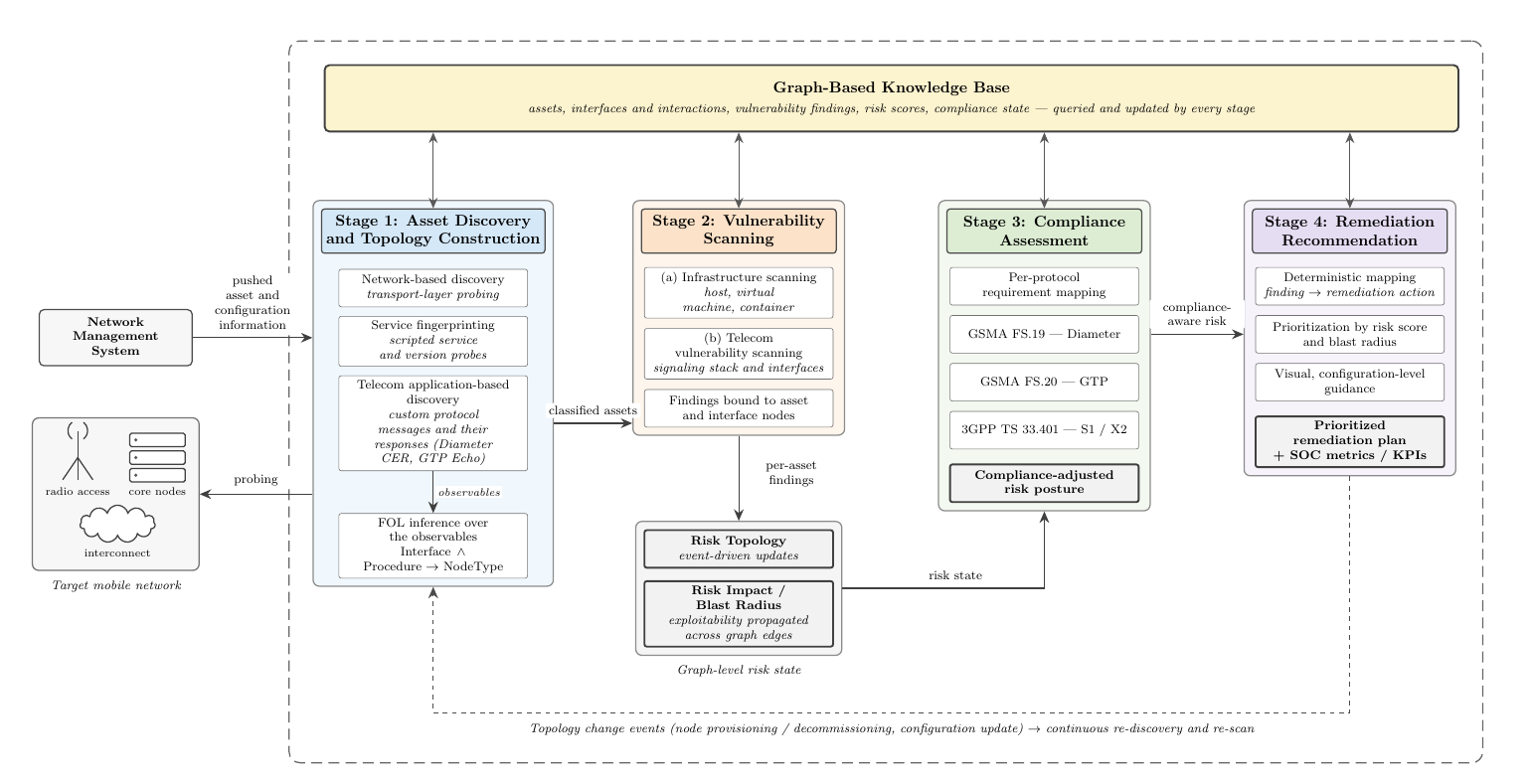}
    \caption{Proposed framework architecture.}
    \label{fig:arch}
\end{figure*}

The proposed framework integrates four stages over a shared,
evolving knowledge base, as illustrated in
Figure~\ref{fig:arch}. Active probing of the target mobile
network and asset and configuration records from the
operator's network management system support discovery,
topology construction, and classification using logical rules.

The resulting topology supports infrastructure scanning,
testing telecom interfaces for vulnerabilities,
exploitability scoring, risk propagation, and security
control assessment informed by standards. Identified
vulnerabilities and
control deviations are linked to their corresponding
assets and interfaces, then mapped to deterministic
remediation and verification procedures.

The representation is generation agnostic, covering
assets and interfaces across 2G--5G networks.
Event-driven execution reassesses affected assets
following network or configuration changes, while
periodic assessments capture unreported changes.

\subsection{System Overview and Knowledge Base}
\label{subsec:knowledge_base}

The knowledge base is a labeled directed graph
$G=(V,E)$, where nodes $v\in V$ represent telecom
assets and edges $(u,v)\in E$ represent observed
interactions. Node attributes include asset type,
addressing information, hostname or realm, vendor,
software or firmware version, deployment form,
and exposed interfaces. Edge labels identify
interfaces, transport protocols, and endpoints.
Vulnerability findings, risk scores, and compliance
results are associated with their corresponding
assets or interfaces.

This representation follows established security
knowledge graph approaches~\cite{zhao_ckg_survey_2024}
and supports both logical discovery rules
(Section~\ref{subsec:asset_disc_and_topology_const})
and topology-aware risk propagation
(Section~\ref{subsec:exploit_scoring_and_risk_prop}).

Active network probing and management-system records
populate the graph. Comparing these sources can reveal
inventory discrepancies: an observed but unregistered
asset may be unmanaged, whereas an unresponsive registered
asset may indicate a stale inventory record. Such
discrepancies are recorded and reported to the operator.

Changes in the knowledge base trigger reassessment
of affected assets, as described in
Section~\ref{subsec:event_driven_assessment}.

\subsection{Asset Discovery and Topology Construction}
\label{subsec:asset_disc_and_topology_const}

A telecom asset is a physical or logical entity
capable of initiating or terminating interfaces for
subscriber-related or operational procedures. Its
interfaces support Operations and Maintenance (O\&M),
control-plane signaling, or user-plane traffic.
Discovery uses addressing information, transport
protocols, and ports to identify candidate assets.

Discovery collects three types of observations.
\emph{Network-based probing} uses transport-layer
messages, such as SCTP INIT and UDP probes, to
identify exposed interfaces. \emph{Service
fingerprinting} applies scripted service and
version detection to identified ports, following
established attack surface mapping techniques
~\cite{everson_survey_2024}.
\emph{Telecom application-based discovery}
executes protocol-specific procedures and extracts
identifying attributes from responses. For example,
a Diameter Capabilities-Exchange-Request provides
application and vendor information through
Attribute-Value Pairs (AVPs), while a GTP Echo
Request provides evidence from another protocol family.

These observations provide facts for classification
through FOL.
$\mathrm{Interface}(\cdot)$ identifies an interface,
transport protocol, and port, while
$\mathrm{Procedure}(\cdot)$ represents a successfully
executed application-layer procedure and its returned
attributes. Rules combine these observations to infer
$\mathrm{NodeType}(\cdot)$.

Let $i_k$ ($k=1,2$) denote two distinct interfaces
on a candidate node, $\mathit{proto}_k$ and
$\mathit{port}_k$ their transport protocols and ports,
$p_k$ the corresponding procedures, and $T$ the
inferred node type. Rule~\ref{eq:disc_rule} illustrates
an evidence pattern requiring corroboration across
the two interfaces:

\begin{multline}
\scalebox{0.85}{$\displaystyle
\big(\mathrm{Interface}(i_1,\mathit{proto}_1,\mathit{port}_1)
\ \lor\
\mathrm{Procedure}(i_1,p_1)\big)\ \land$} \\
\scalebox{0.85}{$\displaystyle
\mathrm{Interface}(i_2,\mathit{proto}_2,\mathit{port}_2)
\ \land\
\mathrm{Procedure}(i_2,p_2)
\ \rightarrow\
\mathrm{NodeType}(T)$}
\label{eq:disc_rule}
\end{multline}

The first interface $i_1$ requires either
transport-layer or application-layer evidence,
whereas the second interface $i_2$ must provide
both. The conjunction therefore requires
cross-interface corroboration before inferring
node type $T$.

FOL rules make classification conditions explicit
and queryable within the knowledge base.
Cross-protocol corroboration helps distinguish
network functions using multiple observations
rather than individual interface characteristics.
The asset taxonomy follows the network functions
and interfaces reviewed by
Tang et al.~\cite{tang_systematic_2022},
supporting classification across mobile generations.

Once classified, the asset and its attributes
are recorded in the knowledge base. Discovered
communication relationships become graph edges
labeled with interface and endpoint information,
forming the topology for subsequent risk analysis.

\subsection{Vulnerability Scanning}
\label{subsec:vuln_scanning}

Discovered assets, interfaces, and topology provide
inputs to two complementary scanning capabilities.

\emph{Infrastructure scanning} examines the
underlying host, whether deployed as a physical
server, virtual machine, container, or pod.
It uses an existing infrastructure vulnerability scanner
rather than implementing a separate host scanner.

\emph{Telecom-specific vulnerability scanning}
examines signaling interfaces and protocol
implementations using an existing signaling
security testing capability. The current
scanning capability focuses on Diameter,
following GSMA FS.19 interconnect security
requirements~\cite{gsma_fs19}.

Separately, the standards-informed security-control
assessment defines filtering checks for Diameter
under GSMA FS.19 and GTP under GSMA FS.20
~\cite{gsma_fs20}, as described in
Section~\ref{subsec:compliance_aware_risk_scoring}.
These checks do not constitute comprehensive
GTP vulnerability scanning. Extending
vulnerability scanning to additional GTP
weaknesses and SS7 under GSMA FS.11
~\cite{gsma_fs11} remains future work.

Both scanning capabilities run in response to
relevant events and during periodic assessments.
Findings are associated with affected assets
or interfaces in the knowledge base for
subsequent exploitability scoring and
risk propagation.

\section{Standards-Informed Security Control Assessment}
\label{subsec:compliance_aware_risk_scoring}

Beyond identifying vulnerabilities (Section~\ref{subsec:vuln_scanning}),
the framework tests enforcement of telecom security controls. These
include GSMA FS.19 Diameter filtering~\cite{gsma_fs19}, FS.20 GTP
filtering~\cite{gsma_fs20}, and network domain protections for S1/X2
under 3GPP TS~33.401~\cite{3gpp_ts33401}. Active tests send messages
that should be filtered or attempt associations that should be rejected,
then evaluate responses against the relevant requirements. Unlike passive
traffic inspection, this can test protections even when representative
signaling traffic is unavailable.

\subsection{Control Catalogue and Applicability}
\label{sec:compliance-derive}

A control is $c=(s,r,k,F_c,\mathcal{T}_c,\rho_c)$, denoting the
standard, clause, category, applicable interfaces, eligible node types
(Section~\ref{sec:compliance-derive}), and verdict rule
(Section~\ref{sec:compliance-verdicts}), respectively. 

Controls are classified into two categories:
\begin{itemize}
    \item \textbf{Filtering controls:} Require a node to discard or reject specific classes of messages, such as the Category-1 messages defined in FS.19
    \item \textbf{Protection controls:} Require an interface to be accessible only through a protected association, such as the IPsec tunnels mandated by TS~33.401 on the S1 and X2 interfaces ~\cite{3gpp_ts33210}
\end{itemize}

Controls are defined independently of individual interfaces: for
example, an invalid Application-Id rejection control is instantiated
for each interface in $F_c$.

The reference data used to evaluate controls are maintained separately from the test logic. For Diameter, these include the Command-Codes permitted on each interface ~\cite[\S3.3.5]{gsma_fs19}, as well as the allocated Application-Ids, Command-Codes, and AVP codes \cite{3gpp_ts29230}. Deviations, such as an unallocated Command-Code, are identified by checking whether a value falls outside the corresponding reference set.

The control catalogue distinguishes controls with
defined test procedures from those that are not yet
supported by executable tests. Controls without
implemented tests are reported as \emph{not assessed}
rather than compliant, preventing untested
requirements from being interpreted as successfully
verified.

Test cases are derived from discovered node roles and interfaces in the
knowledge base (Section~\ref{subsec:knowledge_base}). Logical inference
selects applicable controls without manual per-node assignment, as formalized in Equation~\eqref{eq:compliance-applicable}:

\begin{multline}
  \mathit{Interface}(v, i, \mathit{proto}, \mathit{port})
  \wedge \mathit{Open}(v, \mathit{port}) \\
  \wedge \mathit{NodeType}(v, T) \wedge T \in \mathcal{T}_c
  \wedge i \in F_c
  \rightarrow \mathit{Applicable}(c, v, i)
  \label{eq:compliance-applicable}
\end{multline}

 Here, $\mathcal{T}_c$ denotes the set of node types at which control $c$ is tested. For FS.19 and FS.20, these include nodes that terminate inter-operator traffic, such as Diameter Edge Agents and gateways terminating S8. For TS~33.401, they include base stations and core nodes that terminate S1 and X2, such as the MME. TS~33.401 makes protection of S1 and X2 optional when the interface is trusted, for example because it is physically protected. Whether a link is trusted cannot be observed by probing, so it is supplied by the operator as part of the assessment scope, in the same way as the scanner's vantage point: the operator lists the S1 and X2 links, identified by their endpoint nodes or subnets, that are considered trusted. This declaration is represented by the predicate $\mathit{Trusted}(v, i)$. Test cases on a declared-trusted link are not executed and are reported as \emph{not applicable (declared trusted)}, together with the declaration. They are neither counted as compliant nor omitted, so that the exemption remains visible to an auditor.

As specified in Equation~\eqref{eq:compliance-applicable}, applicability depends on both the node type and the interface. Node type is necessary because the port alone cannot identify the interface. For example, S6a, Rx, S9, and Gx all use Diameter port 3868. The condition $\mathit{Open}(v, \mathit{port})$ further restricts testing to ports that have responded. Ports classified as \emph{open$|$filtered} are excluded to prevent silence from a node that is not listening on the port from being incorrectly interpreted as a compliant silent drop.

Each applicable $(c, v, i)$ combination generates a test case. For filtering controls, the system presents itself to the target as an interconnect partner using its own Diameter identity. Protection controls are tested from a vantage point outside the protected domain, such as the transport network, while the port's open status, $\mathit{Open}(v, \mathit{port})$, is established through discovery from within the domain. All test cases are executed at a capped rate to minimize the impact on live signaling nodes.

\subsection{Active Testing and Verdict Aggregation}
\label{sec:compliance-verdicts}

For each filtering test case, the system constructs a message that the control requires the node to filter, sends it to the target, and evaluates the response. The observed outcome is classified into one of five categories:
\begin{itemize}
\item \emph{Answered}: The node returns a response
\item \emph{Timeout}: The node is alive but does not respond
\item \emph{Connection reset}: The connection is reset after the message is sent
\item \emph{Peer rejection}: The Diameter capabilities exchange fails, indicating that the node does not accept the system as a peer
\item \emph{Unreachable}: The node shows no sign of activity
\end{itemize}

The verdict rule $\rho_c$ maps each observed outcome to a compliance verdict. For Diameter, an answer containing Result-Code \texttt{DIAMETER\_SUCCESS} (2001) indicates that the node processed a message it should have filtered, resulting in a \emph{non-compliant} verdict. Any other Result-Code, or a connection reset after the message, is classified as a \emph{rejection}. An answer without a readable Result-Code is considered \emph{inconclusive}.

For GTP, verdict determination requires an additional step because the protocol does not use Diameter Result-Codes, and compliant border nodes may silently discard invalid messages. To distinguish a silent drop from an unreachable node, the system first sends a GTP Echo Request, which GTP nodes are required to answer. A subsequent timeout is classified as a \emph{silent drop} only if the Echo Request received a response, otherwise, an unreachable node produces an \emph{inconclusive} verdict. A Version-Not-Supported reply or an ICMP port-unreachable message is classified as a \emph{rejection}, while any other response indicates \emph{non-compliance}.

For protection controls, the system attempts to establish an unprotected association by sending an SCTP association carrying an S1 or X2 Setup Request, or a GTP-U packet on S1-U or X2-U. Any S1AP, X2AP, or GTP-U response, including a setup failure, indicates that unprotected traffic reached the node and results in a \emph{non-compliant} verdict. An SCTP abort or ICMP unreachable message is classified as a \emph{rejection}, while the absence of a response is treated as a \emph{silent drop}, since discovery has already confirmed that the node is reachable from within the protected domain. The inter-operator link protection recommended by FS.19~\cite[\S3.4.2]{gsma_fs19} is tested in the same way, by attempting a Diameter capabilities exchange in the clear.

Three distinctions are important when interpreting the results:
\begin{itemize}
    \item \textbf{Silence is a result.} A silent drop is often the strongest compliant outcome and is therefore not treated as an error.
    \item \textbf{Peer rejection does not exercise message-level controls.} If the node rejects the Diameter capabilities exchange, the crafted message is never sent. The case is therefore reported as \emph{not exercised}, rather than compliant. However, the rejection provides evidence for the connection-establishment control in FS.19 \S3.1, which requires border nodes to reject unknown peers.
    \item \textbf{Errors are distinct from results.} A malfunction of the test itself produces an \emph{error}, which is reported separately and is not counted as compliant or non-compliant.
\end{itemize}

A test execution is considered \emph{conclusive}
when a definitive compliance or non-compliance
verdict can be established. The verdicts of all test cases associated with a control on a given interface are aggregated into a status $\sigma(c, v, i)$. The following rules are applied in order, and the first that matches determines the status:
\begin{enumerate}
    \item \textbf{Non-compliant}: at least one case is non-compliant
    \item \textbf{Not assessed}: no case is non-compliant, but at least one case is inconclusive, not exercised, or produced an error, or no test exists for control $c$
    \item \textbf{Compliant}: every case results in a rejection or silent drop
\end{enumerate}

The order reflects the asymmetry of the evidence. A single non-compliant case is sufficient to establish a deviation, since it shows that the node accepted a message it is required to filter. Inconclusive cases may conceal further failures, but they cannot offset an observed one. Conversely, a control is considered compliant only when every case has been conclusively assessed and has passed.

Each status is accompanied by its \emph{coverage}, the number of conclusive cases out of the total number of cases for the control on that interface. For example, a control with one non-compliant and one inconclusive case is reported as non-compliant with a coverage of one out of two. Coverage distinguishes a deviation established on a partially assessed control, which may fail on more messages than were observed, from one established on a fully assessed control. It also shows how close a not-assessed control is to a conclusive result.

The set of deviations associated with a node is defined as
$\mathit{Dev}(v) = \{(c, i) \mid \sigma(c, v, i) = \text{non-compliant}\}$.
Each deviation is recorded in the knowledge base against the corresponding node and interface, along with its coverage and the collected evidence, including the request sent, the response received, and any values incorrectly accepted by the node.

Results are reported as counts by status, standard, category, and node, together with the corresponding coverage, rather than combined into a single score. Such a score could allow compliant controls to offset non-compliant ones, potentially obscuring critical vulnerabilities. FS.19 provides no basis for assigning such weights, and a single missing filter may expose the entire interconnect.

Compliance testing is integrated into the
event-driven pipeline
(Section~\ref{subsec:event_driven_assessment}).
Configuration changes and newly discovered nodes
trigger testing of affected assets, while standards
revisions update the control catalogue and initiate
reassessment across all nodes.

A newly detected or resolved deviation generates
a derived event that triggers only a risk update,
applying Equations~\ref{eq:compliance-coupling}
and~\ref{eq:compliance-spoof} without repeating
control testing. This behavior follows the loop
guard described in
Section~\ref{subsec:event_driven_assessment}.

Deviations and their supporting evidence are
also passed to the remediation stage
(Section~\ref{subsec:remediation_rec}), where
related findings are grouped into fixes and
verified by rerunning the tests that identified them.

\section{Topology-Aware Risk Assessment}
\label{subsec:exploit_scoring_and_risk_prop}

Asset-level vulnerability scores alone do not capture
potential effects on connected network functions.
The proposed framework combines software vulnerabilities,
exposure identified through scanning, and telecom security-control
results in a directed risk graph. Logical rules establish
reachability, while quantitative models calculate local
risk and potential downstream impact.

\subsection{Local Asset Risk Scoring}
\label{subsubsec:local_asset_risk_score}

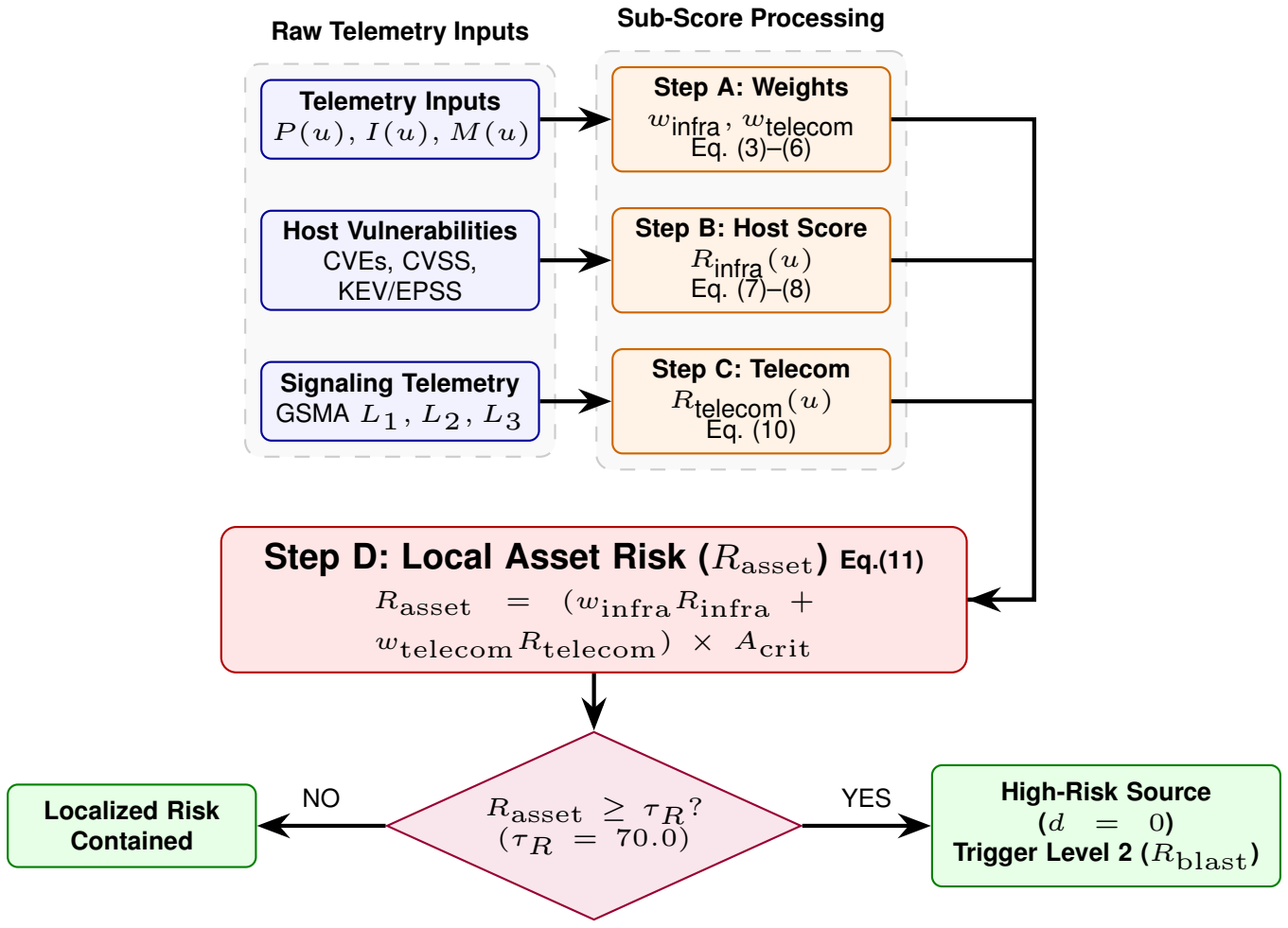
\begin{figure}[htbp]
\centering
\begin{tikzpicture}[
    node distance=0.35cm and 0.4cm,
    font=\sffamily\tiny,
    >=Stealth,
    inputbox/.style={
        draw=blue!60!black,
        fill=blue!5,
        rectangle,
        rounded corners=2pt,
        text width=1.8cm,
        align=center,
        minimum height=0.55cm,
        inner sep=2pt
    },
    procbox/.style={
        draw=orange!80!black,
        fill=orange!10,
        rectangle,
        rounded corners=2pt,
        text width=1.8cm,
        align=center,
        minimum height=0.55cm,
        inner sep=2pt
    },
    combinebox/.style={
        draw=red!70!black,
        fill=red!10,
        rectangle,
        rounded corners=3pt,
        text width=4.2cm,
        align=center,
        minimum height=0.6cm,
        font=\sffamily\scriptsize\bfseries,
        inner sep=3pt
    },
    decisionbox/.style={
        draw=purple!80!black,
        fill=purple!10,
        diamond,
        aspect=2.2,
        text width=1.8cm,
        align=center,
        inner sep=1pt,
        font=\sffamily\tiny\bfseries
    },
    outputbox/.style={
        draw=green!50!black,
        fill=green!10,
        rectangle,
        rounded corners=2pt,
        text width=1.5cm,
        align=center,
        minimum height=0.5cm,
        font=\sffamily\tiny\bfseries
    },
    groupbox/.style={
        draw=gray!40,
        dashed,
        fill=gray!5,
        inner sep=3pt,
        rounded corners=3pt
    }
]

\node [inputbox] (in_exp)
    {\textbf{Telemetry Inputs}\\$P(u), I(u), M(u)$};
\node [inputbox, below=0.35cm of in_exp] (in_vuln)
    {\textbf{Host Vulnerabilities}\\CVEs, CVSS, KEV/EPSS};
\node [inputbox, below=0.35cm of in_vuln] (in_sig)
    {\textbf{Signaling Telemetry}\\GSMA $L_1, L_2, L_3$};

\node [procbox, right=0.5cm of in_exp] (stepa)
    {\textbf{Step A: Weights}\\
    $w_{\text{infra}}, w_{\text{telecom}}$\\
    Eq. (\ref*{eq:e_infra})--(\ref*{eq:w_telecom})};
\node [procbox, right=0.5cm of in_vuln] (stepb)
    {\textbf{Step B: Host Score}\\
    $R_{\text{infra}}(u)$\\
    Eq. (\ref*{eq:r_infra})--(\ref*{eq:exploit_override})};
\node [procbox, right=0.5cm of in_sig] (stepc)
    {\textbf{Step C: Telecom}\\
    $R_{\text{telecom}}(u)$\\
    Eq. (\ref*{eq:r_telecom})};

\node [combinebox,
       below=0.5cm of stepc,
       xshift=-1.1cm,
       text width=5cm] (stepd) {
    Step D: Local Asset Risk ($R_{\mathrm{asset}}$)
    \tiny{Eq.(\ref*{eq:r_asset})}\\
    $R_{\mathrm{asset}} =
    (w_{\mathrm{infra}} R_{\mathrm{infra}} +
    w_{\mathrm{telecom}} R_{\mathrm{telecom}})
    \times A_{\mathrm{crit}}$
};

\node [decisionbox, below=0.4cm of stepd] (gate)
    {$R_{\mathrm{asset}} \ge \tau_R\mathrm{?}$\\
    $(\tau_R = 70.0)$};
\node [outputbox, left=0.9cm of gate] (contained)
    {Localized Risk\\Contained};
\node [outputbox, right=0.9cm of gate,
       text width=2.2cm] (patient0)
    {High-Risk Source ($d=0$)\\
    Trigger Level 2 ($R_{\mathrm{blast}}$)};

\draw [->, thick] (in_exp) -- (stepa);
\draw [->, thick] (in_vuln) -- (stepb);
\draw [->, thick] (in_sig) -- (stepc);

\draw [thick] (stepa.east) -- ++(1.0,0) |- (stepd.east);
\draw [thick] (stepb.east) -- ++(1.0,0) |- (stepd.east);
\draw [->, thick] (stepc.east) -- ++(1.0,0) |- (stepd.east);

\draw [->, thick] (stepd) -- (gate);
\draw [->, thick] (gate) --
    node[above] {\tiny NO} (contained);
\draw [->, thick] (gate) --
    node[above] {\tiny YES} (patient0);

\begin{scope}[on background layer]
    \node [groupbox,
           fit=(in_exp) (in_sig),
           label={above:\textbf{\tiny Raw Telemetry Inputs}}] {};
    \node [groupbox,
           fit=(stepa) (stepc),
           label={above:\textbf{\tiny Sub-Score Processing}}] {};
\end{scope}

\end{tikzpicture}
\caption{Local asset risk-scoring pipeline.}
\label{fig:local_risk_pipeline}
\end{figure}

Before propagation, each Network Function (NF) $u$
receives a local risk score
$R_{\text{asset}}(u)\in[0,100]$, combining host
vulnerabilities, exploitation indicators, and
signaling test results. Figure~\ref{fig:local_risk_pipeline} summarizes the
four scoring steps.

The scoring model derives exposure weights, calculates
infrastructure and telecom component scores, and combines
them with asset criticality to determine local risk.

Infrastructure-oriented hosts and signaling-intensive
functions have different exposure profiles. The framework
derives dynamic weights $w_{\text{infra}}$ (\ref{eq:e_infra}) and
$w_{\text{telecom}}$ (\ref{eq:e_telecom}) from operational telemetry:

\begin{align}
E_{\text{infra}}(u)
    &= \frac{P(u)}{\text{Ref}_{\text{infra}}}
    \label{eq:e_infra} \\
E_{\text{telecom}}(u)
    &= \frac{\beta I(u)+\delta M(u)}
    {\text{Ref}_{\text{telecom}}}
    \label{eq:e_telecom}
\end{align}

Here, $P(u)$ counts exposed non-telecom host ports,
$I(u)$ counts active 3GPP signaling interfaces,
and $M(u)$ counts unique exposed message types
across those interfaces.

The model uses the following design defaults,
informed by operational guidance and telecom
architecture rather than numerically prescribed
by the cited standards:

\begin{itemize}
    \item $\text{Ref}_{\text{infra}}=10.0$:
    Baseline for a highly exposed host, informed by
    CIS guidance on minimizing unnecessary services
    and exposed ports~\cite{cis_controls_81}.

    \item $\text{Ref}_{\text{telecom}}=50.0$:
    Baseline for a highly interconnected signaling
    node, informed by the 5G security architecture
    in 3GPP TS~33.501~\cite{3gpp_ts33501}.

    \item $\beta=2.0$ and $\delta=0.5$:
    Weighting constants reflecting the greater
    structural exposure of an additional signaling
    interface compared with message diversity
    on an existing interface.
\end{itemize}

Relative normalization in Equations~\eqref{eq:w_infra}
and~\eqref{eq:w_telecom} yields
$w_{\text{infra}}(u)+w_{\text{telecom}}(u)=1$:

\begin{align}
w_{\text{infra}}(u)
    &= \frac{E_{\text{infra}}(u)}
    {E_{\text{infra}}(u)+E_{\text{telecom}}(u)}
    \label{eq:w_infra} \\
w_{\text{telecom}}(u)
    &= \frac{E_{\text{telecom}}(u)}
    {E_{\text{infra}}(u)+E_{\text{telecom}}(u)}
    \label{eq:w_telecom}
\end{align}

The host sub-score $R_{\text{infra}}(u)$ combines
Common Vulnerability Scoring System (CVSS) severity
with indicators from the Cybersecurity and
Infrastructure Security Agency (CISA) Known
Exploited Vulnerabilities (KEV) catalog and the
Exploit Prediction Scoring System (EPSS)~\cite{first_cvss4_2023,jacobs_epss_2021}.

For the identified vulnerability set $K$, the
maximum weighted value determines the sub-score calculated in Equation~\eqref{eq:r_infra}:

\begin{equation}
R_{\text{infra}}(u)
= 100 \times \max_{k\in K}
\left(
\alpha_{\mathrm{CVSS}}\frac{\text{CVSS}(k)}{10}
+
(1-\alpha_{\mathrm{CVSS}})e(k)
\right)
\label{eq:r_infra}
\end{equation}

Here, $\alpha_{\mathrm{CVSS}}=0.4$ assigns
40\% weight to normalized CVSS severity and
60\% to exploitation evidence $e(k)$, as defined
in Equation~\eqref{eq:exploit_override}:

\begin{equation}
e(k)=
\begin{cases}
1.0, & \text{if } k\in\text{CISA KEV},\\
\text{EPSS}(k), & \text{otherwise}.
\end{cases}
\label{eq:exploit_override}
\end{equation}

KEV-listed vulnerabilities receive the maximum
exploitation indicator, while other vulnerabilities
use EPSS estimates in $[0,1]$. This is a scoring
override, not a claim of certain future exploitation.

Targeted signaling tests evaluate protocol-level
resilience. For each module informed by the GSMA
FS.11, FS.19, and FS.20 threat models, the observed
failure rate $L_{\text{module}}(u)\in[0,1]$ is defined in Equation~\eqref{eq:l_module}:

\begin{equation}
L_{\text{module}}(u)=
\frac{N_{\text{successful\_exploits}}}
{N_{\text{total\_tests\_executed}}}
\label{eq:l_module}
\end{equation}

Three modules are defined:

\begin{itemize}
    \item $L_{\text{spoof}}(u)$
    ($w_{\text{spoof}}=3.0$):
    Boundary and identity spoofing failure rate,
    measuring the proportion of spoofed header
    or realm payloads accepted by the node.

    \item $L_{\text{state}}(u)$
    ($w_{\text{state}}=2.0$):
    State-machine logic failure rate, measuring
    successful out-of-sequence or illegal state
    transitions.

    \item $L_{\text{priv}}(u)$
    ($w_{\text{priv}}=1.0$):
    Data disclosure rate, measuring probes that
    expose unmasked identifiers, such as
    SUPI or IMSI.
\end{itemize}

The weighted module results yield
$R_{\text{telecom}}(u)\in[0,100]$, as calculated in Equation~\eqref{eq:r_telecom}:

\begin{equation}
R_{\text{telecom}}(u)=
100\left(
\frac{
3L_{\text{spoof}}(u)
+2L_{\text{state}}(u)
+L_{\text{priv}}(u)}
{6}
\right)
\label{eq:r_telecom}
\end{equation}

Local asset risk, calculated in Equation~\eqref{eq:r_asset}, combines the infrastructure and
telecom sub-scores using the Step~A exposure weights
and asset criticality
$A_{\text{crit}}(u)\in[0.1,1.0]$:

\begin{equation}
\begin{split}
R_{\text{asset}}(u)
= \Big(
w_{\text{infra}}(u)R_{\text{infra}}(u)
+ {}\\
w_{\text{telecom}}(u)R_{\text{telecom}}(u)
\Big)A_{\text{crit}}(u)
\end{split}
\label{eq:r_asset}
\end{equation}

A node satisfying
$R_{\text{asset}}(u)\ge\tau_R=70.0$
is designated a \emph{high-risk source node}
($d=0$), triggering downstream impact modeling.
This designation indicates elevated modeled risk,
not a verified compromise.

The reference values and weighting constants are
design defaults rather than experimentally calibrated
values. The exposure parameters in Step~A follow
structural reasoning and the cited security guidance.
The severity--exploitability balance
$\alpha_{\mathrm{CVSS}}=0.4$ combines CVSS,
KEV, and EPSS, while module weights
$w_{\text{spoof}}=3.0$,
$w_{\text{state}}=2.0$, and
$w_{\text{priv}}=1.0$ prioritize the three
failure classes according to their assumed
impact on interconnect trust.

The thresholds $\tau_R=70.0$ and $\tau_C=0.50$
are operational defaults for high-risk source
selection and edge traversability, respectively.
The propagation decay exponent
$\alpha_{\mathrm{decay}}=1.0$ is also a design
default. Sensitivity analysis and deployment-specific
calibration remain future work, as discussed in
Section~\ref{sec:conclusion}.

An illustrative local-risk calculation is provided
in Appendix~\ref{app:local-risk-example}.

\subsection{Network Risk Propagation and Blast Radius}
\label{subsec:network_risk_propagation}

To represent lateral-movement paths in Service-Based
Architectures (SBA) and cores spanning multiple generations, the
directed attributed risk graph is defined in Equation~\eqref{eq:graph_def}:

\begin{equation}
\mathcal{G} = (V, E, \mathbf{A}, \mathbf{C})
\label{eq:graph_def}
\end{equation}

where $V$ is the set of network function vertices, such
as Access and Mobility Management Function (AMF),
Session Management Function (SMF), Unified Data
Management (UDM), and User Plane Function (UPF).
$E\subseteq V\times V$ represents directed
communication links, including N2, N4, N11,
and service-based interfaces using HTTP/2.
$\mathbf{A}$ stores node attributes, including
vulnerabilities $\mathcal{K}$, signaling failure
ratios $L_m$, and asset criticality
$A_{\text{crit}}\in[0.1,1.0]$.
$\mathbf{C}$ contains edge coupling weights
$C_{u,v}\in(0,1]$, reflecting interface
privilege levels and boundary access constraints.

\subsubsection{Blast Radius Model}

Downstream impact $B_u$, defined in Equation~\eqref{eq:blast_u}, combines path coupling,
distance decay, criticality, and the local risk
of reachable nodes. Distance decay is defined as
$\gamma(d)=d^{-\alpha_{\mathrm{decay}}}$ for
positive hop distances:

\begin{equation}
B_u=
\sum_{v\in\mathcal{I}(u)}
\left(
\gamma(\operatorname{dist}(u,v))
C_{\text{path}(u,v)}
A_{\text{crit}}(v)
\frac{R_{\text{asset}}(v)}{100}
\right)
\label{eq:blast_u}
\end{equation}

Here, $\mathcal{I}(u)$ contains downstream
impacted nodes. Both downstream criticality
and exposure influence the score, so a new
finding on $v$ may therefore change the
blast radius of nodes that can reach $v$.

The blast-radius metric estimates the potential
impact across the network of a security finding,
such as a vulnerability or misconfiguration,
at a high-risk source node. It considers
the extent of propagation through reachable
assets, interface coupling, propagation
distance, and downstream asset criticality
and local risk. Including $R_{\text{asset}}(v)$
emphasizes reachable assets with higher
security exposure, while $A_{\text{crit}}(v)$
reflects their operational importance.
The maximum propagation depth is captured
separately by $D(u)$. Thus, the metric
represents potential impact weighted by risk
rather than confirmed compromise.

The distance $\operatorname{dist}(u,v)$ is
the shortest hop count over traversable edges.
When multiple paths connect two nodes, the
strongest bottleneck coupling, defined in Equation~\eqref{eq:coupling}, is used:

\begin{equation}
    C_{\text{path}(u,v)}
=
\max_{p:u\leadsto v}
\min_{(x,y)\in p}C_{x,y},
\label{eq:coupling}
\end{equation}

where $p$ ranges over simple traversable paths.
Each downstream node contributes once because
$\mathcal{I}(u)$ is a set. Reachability based on shortest paths prevents cycles from inflating
the recorded propagation depth.

The composite blast-radius score is defined in Equation~\eqref{eq:r_blast}:

\begin{equation}
R_{\text{blast}}(u)=
\min\left(
100,\,
R_{\text{asset}}(u)
\left[1+\ln(1+B_u)\right]
\right)
\label{eq:r_blast}
\end{equation}

\subsubsection{Reachability and Propagation Depth}

Topology-aware analysis uses four predicates
over network functions $V$:

\begin{itemize}
    \item $\text{HighRisk}(u)$:
    True when $R_{\text{asset}}(u)\ge\tau_R$.

    \item $\text{Traversable}(u,v)$:
    True when edge coupling meets $\tau_C$.

    \item $\text{Reachable}(u,v,d)$:
    True when the shortest traversable path
    from $u$ to $v$ has $d$ hops.

    \item $\text{Impacted}(u,v)$:
    True when $v$ is potentially impacted
    by high-risk source $u$.
\end{itemize}

Link traversability is defined by Equation~\eqref{eq:traverse}:

\begin{equation}
\begin{aligned}
\forall u\,\forall v\Big(
\text{Traversable}(u,v)\iff{}\\
\exists c\,
(\text{Connected}(u,v,c)\land c\ge\tau_C)
\Big)
\end{aligned}
\label{eq:traverse}
\end{equation}

Self-reachability has depth zero, as stated in Equation~\eqref{eq:reach_0}:

\begin{equation}
\forall u\,
\text{Reachable}(u,u,0)
\label{eq:reach_0}
\end{equation}

To retain only shortest distances, a node is
assigned to depth $d+1$ when it can be reached
from depth $d$ but has not appeared in an
earlier level, as formalized in Equation~\eqref{eq:reach_ind}:

\begin{equation}
\begin{aligned}
\text{Reachable}(u,w,d+1)\iff{}&
(w\neq u)\\
&\land\exists v[
\text{Reachable}(u,v,d)\\
&\qquad\land\text{Traversable}(v,w)]\\
&\land\neg\exists j\le d\;
\text{Reachable}(u,w,j).
\end{aligned}
\label{eq:reach_ind}
\end{equation}

This recurrence assigns each reachable node
its minimum hop distance. Cycles cannot create
additional levels, and in a finite graph the
maximum of the minimum hop distances is at most
$|V|-1$.

The downstream impact set is defined in Equation~\eqref{eq:I_u}:

\begin{equation}
\begin{aligned}
\mathcal{I}(u)=
\{v\in V\mid&
\text{HighRisk}(u)\land u\neq v\\
&\land\exists d>0\;
\text{Reachable}(u,v,d)\}.
\end{aligned}
\label{eq:I_u}
\end{equation}

The maximum propagation depth is defined
in Equation~\eqref{eq:D_u} as the greatest minimum hop distance among
impacted nodes, or zero if none exists:

{\small
\begin{equation}
D(u)=
\begin{cases}
\max\{d\mid\exists v\in\mathcal{I}(u):
\text{Reachable}(u,v,d)\},
&\mathcal{I}(u)\neq\varnothing,\\
0,&\mathcal{I}(u)=\varnothing.
\end{cases}
\label{eq:D_u}
\end{equation}
}

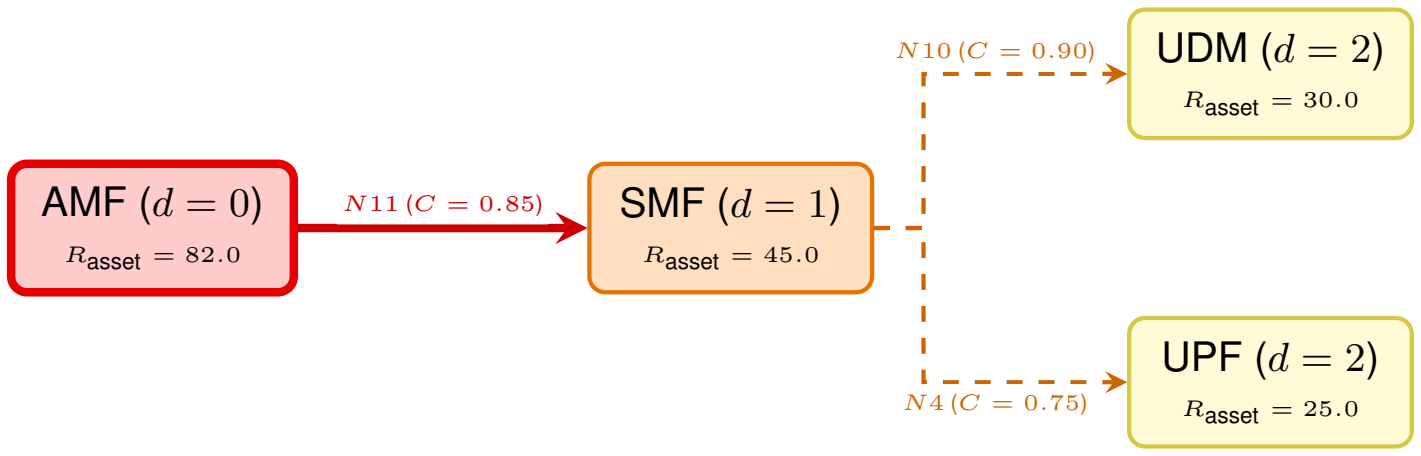
\begin{figure}[htbp]
\centering
\begin{tikzpicture}[
    scale=0.85, transform shape,
    patient_zero/.style={
        rectangle, rounded corners=3pt,
        draw=red!90!black, fill=red!20,
        ultra thick, minimum width=2.2cm,
        minimum height=1.0cm,
        align=center, font=\small\sffamily
    },
    primary_risk/.style={
        rectangle, rounded corners=3pt,
        draw=orange!90!black, fill=orange!25,
        thick, minimum width=2.2cm,
        minimum height=1.0cm,
        align=center, font=\small\sffamily
    },
    secondary_risk/.style={
        rectangle, rounded corners=3pt,
        draw=yellow!80!black, fill=yellow!20,
        thick, minimum width=2.2cm,
        minimum height=1.0cm,
        align=center, font=\small\sffamily
    },
    active_edge/.style={
        ->, >=stealth, red!80!black, ultra thick
    },
    propagated_edge/.style={
        ->, >=stealth, orange!80!black, thick, dashed
    },
    edge_label/.style={
        font=\tiny\sffamily,
        fill=white, inner sep=2pt,
        rounded corners=1pt
    }
]

\node[patient_zero] (amf) at (0,0)
    {AMF ($d=0$)\\
    \tiny $R_{\text{asset}}=82.0$};

\node[primary_risk] (smf) at (4.5,0)
    {SMF ($d=1$)\\
    \tiny $R_{\text{asset}}=45.0$};

\node[secondary_risk] (udm) at (8.7,1.2)
    {UDM ($d=2$)\\
    \tiny $R_{\text{asset}}=30.0$};

\node[secondary_risk] (upf) at (8.7,-1.2)
    {UPF ($d=2$)\\
    \tiny $R_{\text{asset}}=25.0$};

\draw[active_edge] (amf) --
    node[edge_label, above]
    {$N11$ ($C=0.85$)} (smf);

\draw[propagated_edge]
    (smf.east) -- (6.0,0) -- (6.0,1.2) --
    node[edge_label, above, pos=0.35]
    {$N10$ ($C=0.90$)} (udm.west);

\draw[propagated_edge]
    (smf.east) -- (6.0,0) -- (6.0,-1.2) --
    node[edge_label, below, pos=0.35]
    {$N4$ ($C=0.75$)} (upf.west);

\end{tikzpicture}
\caption{Illustrative risk propagation topology.}
\label{fig:risk_graph}
\end{figure}

Figure~\ref{fig:risk_graph} illustrates
potential propagation across AMF, SMF,
UDM, and UPF functions in a 5G core.

The red node represents the high-risk source
($d=0$), orange denotes a function impacted at the first
hop, and yellow indicates functions at the second hop.

For illustration, consider an AMF with
$P(u)=2$, $I(u)=3$, and $M(u)=30$.
The exposure-weight equations give
$w_{\text{infra}}=0.3226$ and
$w_{\text{telecom}}=0.6774$.
A severe KEV-listed vulnerability with
CVSS $=9.8$ gives:

\[
R_{\text{infra}}
=100(0.4(0.98)+0.6)
=99.20.
\]

For signaling failure rates
$L_{\text{spoof}}=0.90$,
$L_{\text{state}}=0.71$, and
$L_{\text{priv}}=0.31$:

\[
R_{\text{telecom}}
=
100\frac{3(0.90)+2(0.71)+0.31}{6}
=73.83.
\]

The resulting AMF local risk is:

\begin{equation*}
R_{\text{asset}}(\text{AMF})
=
0.3226(99.20)+0.6774(73.83)
\approx82.0.
\end{equation*}

The AMF therefore exceeds the high-risk
threshold $\tau_R=70.0$.
The N11 link to SMF is traversable because
$C_{\text{AMF,SMF}}=0.85\ge0.50$.
UDM and UPF are reached through SMF at
depth two, giving $D(\text{AMF})=2$.

With unit criticality for all downstream
nodes and $\alpha_{\mathrm{decay}}=1.0$,
the bottleneck couplings are $0.85$
for SMF, $0.85$ for UDM, and $0.75$
for UPF. Thus:

\begin{equation*}
\begin{split}
B_{\text{AMF}}
&=1(0.85)(1)\frac{45}{100}\\
&\quad+0.5(0.85)(1)\frac{30}{100}\\
&\quad+0.5(0.75)(1)\frac{25}{100}\\
&=0.60375.
\end{split}
\end{equation*}

The composite blast-radius score becomes:

\begin{equation*}
\begin{split}
R_{\text{blast}}(\text{AMF})
&=\min(100,82[1+\ln(1.60375)])\\
&=\min(100,120.73)=100.
\end{split}
\end{equation*}

The composite score saturates at its ceiling, while the uncapped downstream accumulation $B_u$ provides additional differentiation between sources whose final scores reach 100.

\subsection{Compliance-Driven Risk Updates}
\label{sec:compliance-coupling}
Control deviations affect edge traversability and signaling risk.

Filtering controls at the border prevent messages from a partner network from reaching nodes within the operator's network. When a required filter is missing, the inter-operator edges it protects become traversable by those messages. Let $E_c(v)$ denote the set of inter-operator edges of node $v$ whose interface labels belong to $F_c$. For each deviation $(c, i) \in \mathit{Dev}(v)$, the coupling of these edges is raised to the lateral-movement threshold, as defined in Equation~\eqref{eq:compliance-coupling}:
\begin{equation}
  C'(v, w) = \max\bigl(C(v, w), \tau_C\bigr)
  \quad \text{for all } (v, w) \in E_c(v)
  \label{eq:compliance-coupling}
\end{equation}
By Equation~\eqref{eq:traverse}, these edges become traversable, and the impacted sets $\mathcal{I}(u)$ and blast-radius scores defined in Section~\ref{subsec:exploit_scoring_and_risk_prop} are recomputed on the updated graph. Once the deviation is resolved, the original coupling values are restored.

For a change to a border edge to affect the risk scores, the node on the opposite side must be designated as a high-risk source node. The partner network is therefore represented by an external node $x_P$, connected to the operator's border node. This node is neither probed nor assigned findings. Following the FS.19 threat model, which treats the interconnect as untrusted, the external node is assigned an assumed local risk according to Equation~\eqref{eq:compliance-partner}:
\begin{equation}
  R_{\mathit{asset}}(x_P) = R_{\mathit{ext}} \geq \tau_R
  \label{eq:compliance-partner}
\end{equation}

This ensures that $\mathit{HighRisk}(x_P)$ holds, allowing $I(x_P)$ to represent the portion of the operator's network reachable by an attacker in the partner network. The resulting $R_{\mathit{blast}}(x_P)$ measures the operator's exposure through the border and is ranked alongside the operator's own nodes.

For example, when the DEA filters Category-1 messages, the border edge is not traversable and $\mathcal{I}(x_P)$ is empty. If this filtering control is missing, $\mathcal{I}(x_P)$ expands to include the DEA and the nodes behind it, such as the DRA, HSS, MME, and PCRF, even though these nodes were not directly probed. Consequently, $R_{\mathit{blast}}(x_P)$ increases. This scenario is evaluated in Section~\ref{sec:evaluation}, while remediation targets the recorded deviation identifying the DEA and the missing control (Section~\ref{subsec:remediation_rec}).

The set $E_c(v)$ includes only inter-operator edges. Therefore, deviations from TS~33.401 do not modify edge coupling in the present instantiation. Unlike the inter-operator threat model, the attacker in this case is positioned within the transport network rather than a partner network. Introducing an external node in the transport network, analogous to $x_P$, would extend the same coupling mechanism to S1 and X2, but such a node is not modeled in the present instantiation.

The anti-spoofing test cases also measure the boundary and identity spoofing failure rate introduced in Step~C of Section~\ref{subsec:exploit_scoring_and_risk_prop}. Following Equation~\eqref{eq:l_module}, this rate is computed from the test results in Equation~\eqref{eq:compliance-spoof}:
\begin{equation}
  L_{\mathit{spoof}}(u) =
  \frac{|\{\text{non-compliant spoofing cases at } u\}|}
       {|\{\text{conclusive spoofing cases at } u\}|}
  \label{eq:compliance-spoof}
\end{equation}
Here, \emph{conclusive} refers to test cases with definitive outcomes, excluding those classified as not assessed. Consequently, an unreachable node  contributes to neither the numerator nor the denominator. If fewer than two spoofing cases at $u$ are conclusive, including none, $L_{\text{spoof}}(u)$ is undefined rather than zero, consistent with reporting untested controls as not assessed, since a single case can only yield a rate of 0 or 1. The telecom sub-score is then computed from the remaining modules (Section~\ref{subsec:exploit_scoring_and_risk_prop}).

\section{Remediation and Event-Driven Reassessment}
\label{sec:remediation_event_driven}

The framework translates vulnerability findings and security-control
deviations into deterministic remediation plans, then updates the
security state as network conditions change. Recommendations are
matched to recorded evidence, prioritized, and verified following
application. Event-driven processing limits reassessment to affected
assets and their dependencies, while periodic sweeps account for
changes not captured by events.

\subsection{Deterministic Remediation Planning}
\label{subsec:remediation_rec}

Infrastructure scanning
(Section~\ref{subsec:vuln_scanning}) and
security-control testing
(Section~\ref{subsec:compliance_aware_risk_scoring})
produce findings that require remediation. However,
multiple findings may share the same underlying
cause and be resolved by one fix. For example,
a border node may fail Category-1 filtering tests
across three controls and interfaces, while a
single configuration change addresses all failures.

The framework maps findings to predefined fixes,
groups related findings, adapts recommendations to
the affected platforms, prioritizes plan items,
and verifies their effectiveness. The process is
deterministic: identical findings and catalogue
entries produce the same plan, with every
recommendation traceable to its supporting evidence.
Fixes are not generated by a learned model.

\subsubsection{Rule Catalogue and Finding Grouping}

Each recommendation is defined as in \eqref{eq:rec_def}:

\begin{equation}
    a=(\mathcal{M}_a,\mathcal{S}_a,e_a,
\mathcal{V}_a,\mathcal{X}_a),
\label{eq:rec_def}
\end{equation}

where $\mathcal{M}_a$ specifies the rule for matching findings, $\mathcal{S}_a$ the ordered remediation steps,
$e_a\in\{\mathit{low},\mathit{medium},\mathit{high}\}$
the effort level, $\mathcal{V}_a$ the verification
test, and $\mathcal{X}_a$ an optional escalation
rule (Section~\ref{sec:remediation-escalation}).
The set of recommendations is denoted by
$\mathcal{A}$.

Remediation steps specify the configuration file,
keys to add, modify, or remove, recommended
values, and examples in the target platform's
syntax. They reference relevant requirements,
such as GSMA FS.19 Category~1 or
3GPP TS~29.272 for S6a
~\cite{gsma_fs19,3gpp_ts29272}.
Fixes may involve configurations, patches,
architectural changes, or operational procedures.

The catalogue is maintained separately from
the matching logic, allowing platform variants
and new protections to be added independently.
Recommendations cover interconnect filtering,
transport security, management-plane hardening,
and host security, including patching, exposure
restriction, and authentication hardening.
The evaluation catalogue is described in
Section~\ref{sec:eval-setup}.

Let $\mathcal{F}$ be the set of findings.
The matching function defined in Equation (\ref{eq:matching}) assigns each finding $f$ to at most one recommendation.

\begin{equation}
    \mu:\mathcal{F}\rightarrow
    \mathcal{A}\cup\{\bot\}
    \label{eq:matching}
\end{equation}

Here, $\mu(f)=\bot$ indicates
that no matching fix exists. Matching first
considers exact test-case or scanner-template
identifiers, followed by pattern matches,
selecting the most specific applicable rule.

Unmatched findings remain visible in an
\emph{unmapped} group, listed last in the plan,
so gaps in remediation coverage are not hidden.

A finding is \emph{open} when it represents
an unresolved vulnerability or a non-compliant verdict
that has not been dismissed as a false positive.

Open findings mapped to recommendation $a$
are grouped into one plan item as shown in Equation (\ref{eq:plan_item}):

\begin{equation}
    p_a= \{f\in\mathcal{F}\mid f\text{ is open}\land\mu(f)=a\}.
    \label{eq:plan_item}
\end{equation}

Each plan item identifies the affected nodes
and findings. For example, nine failed
Category-1 test cases at the border can be
consolidated into one item. The remediation
plan is recomputed from current findings
rather than stored persistently, ensuring
that resolved and newly detected issues
are reflected.

Recommendations are defined generically but
adapted using each node's vendor, software,
and type, as identified during discovery
(Section~\ref{subsec:asset_disc_and_topology_const}).
When no platform variant matches, all available
variants are presented for operator selection.

Configuration examples incorporate the evidence
collected during assessment. For example,
a Category-1 filtering recommendation identifies
the Application-Ids and Command-Codes incorrectly
accepted by the target. Existing values are shown
alongside recommended values when available.

Information absent from the knowledge base,
such as the home realm or authorized peer list,
is not inferred. Instead, the recommendation
retains explicit placeholders requiring operator
input.

Platform variants are categorized as:

\begin{itemize}
    \item \textbf{Concrete variants:}
    Verified syntax specific to the platform that
    can be applied as provided.

    \item \textbf{Illustrative variants:}
    Configuration guidance for products with
    syntax that depends on the vendor, including Diameter
    edge agents and GTP firewalls. Operators
    must translate these examples into the
    appropriate platform syntax.
\end{itemize}

\subsection{Remediation Prioritization and Verification}
\label{subsec:remediation_prioritization}

After findings are mapped to recommendations, the framework
identifies cases requiring broader protection, ranks candidate
remediation actions, and defines the tests needed to verify their
implementation. The escalation and ranking rules are specified below.

\subsubsection{Escalation and Prioritization}
\label{sec:remediation-escalation}

A targeted fix addresses gaps in an existing
protection. When most or all relevant tests
fail, a broader protection may be required.
For instance, repeated filtering failures
may justify a default-deny baseline rather
than individual rules for accepted messages.

A recommendation $a$ can therefore identify
a broader recommendation $a^{+}$ and two
escalation parameters:

\begin{itemize}
    \item $\theta_a\in(0,1]$:
    Minimum failure ratio among conclusively
    assessed cases. At $\theta_a=1$, all
    assessed cases must fail, while lower values
    permit earlier escalation.

    \item $n_a\ge1$:
    Minimum number of conclusive cases required
    before evaluating the failure ratio,
    preventing escalation on insufficient
    evidence.
\end{itemize}

Let $\mathit{fail}_a(v)$ and
$\mathit{pass}_a(v)$ count the failed and
passed cases on node $v$ associated with
recommendation $a$. Escalation to $a^{+}$
occurs when the conditions in
Equation~\eqref{eq:remediation-escalation} are satisfied:

\begin{equation}
\mathit{fail}_a(v)+\mathit{pass}_a(v)\ge n_a
\;\wedge\;
\frac{\mathit{fail}_a(v)}
{\mathit{fail}_a(v)+\mathit{pass}_a(v)}
\ge\theta_a
\label{eq:remediation-escalation}
\end{equation}

Not-assessed cases are excluded from these
counts. Passed cases contribute to the
evidence threshold and denominator but
do not require remediation.

Escalation is evaluated independently per
node. With $\theta_a=1$ and $n_a=2$,
a border node failing all three assessed
Category-1 cases receives a default-deny
recommendation, whereas a node failing
two of three receives targeted filtering
rules for the accepted messages.

Remediation plan items are ranked according to
the severity and criticality of the findings
they resolve, relative to implementation effort.

Each finding $f$ on node $v$ receives the weight
defined in Equation~\eqref{eq:remediation-weight}:

\begin{equation}
w(f)=s(f)\cdot\kappa(v)
\label{eq:remediation-weight}
\end{equation}

The severity factor $s(f)$ is 10, 6, 3, or 1
for critical, high, medium, or low severity.
Node criticality $\kappa(v)$ is assigned as follows:

\begin{itemize}
    \item 2.0 for subscriber data functions
    (HSS, UDM, AUSF).
    \item 1.5 for control-plane and signaling
    functions (MME, AMF, SMF, PCRF,
    and Diameter agents).
    \item 1.25 for gateways, user-plane
    functions, and unknown node types.
    \item 1.0 for access-network nodes.
\end{itemize}

For plan item $p$ containing $n$ findings,
let $w_1\ge w_2\ge\cdots\ge w_n$
be their weights in descending order.
The priority score is calculated in
Equation~\eqref{eq:remediation-priority}:

\begin{equation}
\mathit{Prio}(p)=
\frac{
\displaystyle\sum_{k=1}^{n}
\frac{w_k}{\sqrt{k}}
+\lambda\max_{f\in p}\mathrm{EPSS}(f)
}{
\eta(e_p)
}
\label{eq:remediation-priority}
\end{equation}

Here, $\lambda=10$ scales the contribution
of exploit probability. The effort factor
$\eta(e_p)$ takes values 1.0, 1.5, and 2.5
for low, medium, and high effort,
respectively.

The damping term $1/\sqrt{k}$ preserves
the full weight of the most severe finding,
rewards fixes that address multiple findings,
and reduces the influence of finding volume.
For example, a critical finding on an HSS
($w=20$) contributes more than the combined
damped weight of sixty low-severity findings
on access-network nodes (approximately 14.1).

The exploit probability term contributes at
most 10 and is not damped. Equal priority
scores are resolved by favoring the item
addressing more findings, and the unmapped group
remains last.

This ranking considers the criticality of each node type
rather than its position in the graph. It therefore
prioritizes fixes based on their findings,
not directly on expected blast-radius
reduction. Incorporating changes in
$R_{\text{blast}}$, including exposure of
the external partner node $x_P$
(Section~\ref{subsec:compliance_aware_risk_scoring}),
remains future work
(Section~\ref{sec:conclusion}).

\subsubsection{Verification}

Each recommendation specifies the verification
procedure corresponding to the finding type:

\begin{itemize}
    \item \textbf{Security-control fixes:}
    Rerun the compliance tests associated
    with the affected controls.

    \item \textbf{Patches:}
    Rerun vulnerability scanning.

    \item \textbf{Exposure fixes:}
    Rerun asset discovery.
\end{itemize}

Applying a fix generates an event indicating a configuration
change, which triggers reassessment of the relevant
stage on the modified node
(Section~\ref{subsec:event_driven_assessment}).
New results replace previous verdicts for
the same test and node.

A finding is closed through verification only
when the corresponding test confirms that the
weakness or deviation has been resolved.
Inconclusive or unexercised tests do not
establish successful remediation, so the
finding remains open.

When all previously failed cases associated
with a deviation pass, the deviation is
resolved. A derived event restores the original
coupling values of affected border edges,
as described in
Section~\ref{subsec:compliance_aware_risk_scoring}.

Analysts may manually close findings or dismiss
false positives, removing them from the
remediation plan. However, manual closure
is not considered verified. The evaluation
in Section~\ref{sec:evaluation} counts
only findings closed after successful
verification tests.

\subsection{Event-Driven Reassessment}
\label{subsec:event_driven_assessment}

Periodic assessments provide snapshots of the
network security state. Between assessments,
assets may be provisioned, reconfigured, or
decommissioned, partner connections may change,
and vulnerability exploitability information
may be updated. Such changes can affect both
the directly involved assets and connected
network functions.

The framework therefore uses event-driven
reassessment, complemented by periodic full
sweeps to detect unreported changes.

An event is represented as in Equation (\ref{eq:event})

\begin{equation}
    \varepsilon=(\tau,s,t),
    \label{eq:event}
\end{equation}

where $\tau$ is the event type, $s$ is the
affected subject (node, interface, finding,
vulnerability record, or security standard),
and $t$ is the timestamp.

Events originate from four sources:

\begin{itemize}
    \item \textbf{Network observations:}
    Discovery detects node appearance,
    disappearance, or interface changes.

    \item \textbf{Operator management system:}
    Assets are provisioned, decommissioned,
    or reconfigured.

    \item \textbf{Assessment stages:}
    Scanning identifies new findings or
    control testing detects deviations.

    \item \textbf{External knowledge:}
    KEV membership, EPSS scores, or
    security standards are updated.
\end{itemize}

Each event is recorded in the same transaction
as the change it represents, ensuring that
the event history can be replayed.

\begin{figure}[h]
\centering
\begin{tikzpicture}
  \node[src] (net)  at (0, 0.75) {Network};
  \node[src] (mgmt) at (0, 0)    {Management\\[-2pt]system};
  \node[src] (ext)  at (0,-0.75) {External\\[-2pt]knowledge};

  \node[draw=kLine, fill=white, cylinder, shape border rotate=90, aspect=0.2,
        align=center, font=\scriptsize, minimum width=16mm, minimum height=11mm,
        inner sep=0.5pt] (log) at (1.8,0)
        {Event log\\[-1pt]$\varepsilon=(\tau,s,t)$};
  \node[stp] (scope) at (3.6,0) {\textbf{1)} Impact\\[-2pt]scoping};
  \node[stp] (bind)  at (5.4,0) {\textbf{2)} Stage\\[-2pt]binding};
  \node[stp, fill=kRisk, draw=kEdge, dashed, minimum height=5.6mm,
        below=1.5mm of bind] (guard) {\textbf{4)} Loop guard};
  \node[state, text width=16.4mm] (rstate) at (7.2,0)
        {\textbf{Risk state}\\[-1pt]$R_\mathrm{asset}, R_\mathrm{blast}$};

  \foreach \s in {net,mgmt,ext} \draw[ar] (\s.east) -- (log.west);
  \draw[ar] (log) -- (scope);
  \draw[ar] (scope) -- (bind);

  \node[stage, fill=kDisc] (disc) at (1.8,-2.45) {Discovery};
  \node[stage, fill=kVuln] (vuln) at (3.6,-2.45) {Vuln.\\[-2pt]scanning};
  \node[stage, fill=kComp] (comp) at (5.4,-2.45) {Control\\[-2pt]testing};
  \node[state] (risk) at (7.2,-2.45) {\textbf{3)} Risk\\[-2pt]update};
  \draw[ar] (disc) -- (vuln);
  \draw[ar] (vuln) -- (comp);
  \draw[ar] (comp) -- (risk);
  \draw[ar] (risk) -- (rstate);

  \begin{scope}[on background layer]
    \node[draw=kThin, fill=white, rounded corners=3pt, inner sep=1.6mm,
          fit=(disc)(risk)] (exec) {};
  \end{scope}
  \draw[ar] (guard.south) -- (guard.south |- exec.north);

  \draw[fb] ([xshift=-3mm]exec.north -| log.south) -- ([xshift=-3mm]log.south);
  \node[lbl, anchor=west] at ($([xshift=-2.5mm]log.south)!0.5!([xshift=-2.5mm]exec.north -| log.south)$)
        {derived\\[-2pt]events};

  \node[lbl, anchor=north] (sweep) at ([yshift=-5.5mm]exec.south)
        {\textbf{5)} Periodic sweep, $S=V$};
  \draw[sw] (sweep.north) -- (exec.south);
\end{tikzpicture}
\caption{Event-driven reassessment.}
\label{fig:event-loop}
\end{figure}
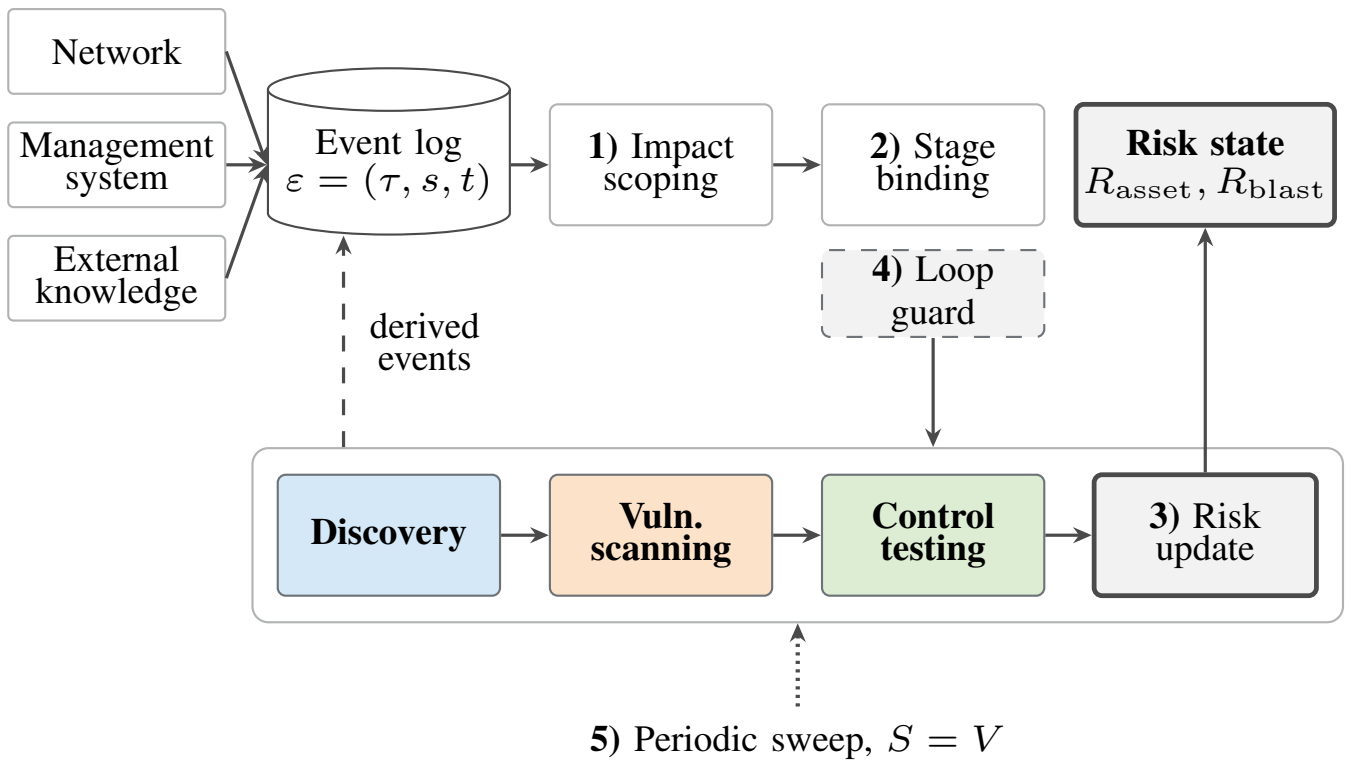

As shown in Fig.~\ref{fig:event-loop},
event processing comprises impact scoping,
stage binding, targeted execution with
incremental risk updates, and a loop guard.
A periodic sweep complements these steps.

Figure~\ref{fig:event-loop} illustrates
the pipeline for processing events. Solid arrows
show event flow, dashed arrows represent
events generated by assessment stages,
and the dotted arrow denotes the periodic
sweep.

Events enter a durable log, undergo impact
scoping (step~1) and stage binding (step~2),
then execute the applicable stages in order:
discovery, vulnerability scanning, control
testing, and risk update (step~3).
Derived events return to the log subject
to the loop guard (step~4).
Periodic sweeps (step~5) execute all
stages over the full graph.

\subsubsection{Impact Scoping and Stage Binding}

The scope $S(\varepsilon)$ contains the
nodes whose security states may be affected
by an event. It is selected according
to event type:

\begin{itemize}
    \item \textbf{Node appearance or interface
    change:} The affected node and its direct
    neighbors, whose interaction edges may
    change.

    \item \textbf{Node decommissioning:}
    Former neighbors of the removed node,
    whose reachability may change.

    \item \textbf{Configuration change:}
    The reconfigured node.

    \item \textbf{New vulnerability finding:}
    The affected node $v$ and all nodes
    from which $v$ is reachable, since its
    local risk may influence their blast radius.

    \item \textbf{Exploitation-data update:}
    All nodes containing the affected
    vulnerability $k$.

    \item \textbf{Standard revision:}
    All nodes, $S(\varepsilon)=V$, to
    reassess applicable controls.
\end{itemize}

For a new finding on node $v$,
the reverse impact set is defined as shown in (\ref{eq:rev_impact}):

\begin{equation}
    \mathcal{I}^{-}(v)= \{u\in V\mid v\in\mathcal{I}(u)\}.
    \label{eq:rev_impact}
\end{equation}

This set contains all modeled sources whose
impact sets include $v$
(Section~\ref{subsec:exploit_scoring_and_risk_prop}).

For a node set $X\subseteq V$, Equation (\ref{eq:rev_impact_set}) defines the set

\begin{equation}
   \mathcal{I}^{-}(X)= \bigcup_{v\in X}\mathcal{I}^{-}(v). 
   \label{eq:rev_impact_set}
\end{equation}

The scope of a new finding (\ref{eq:scope}) is therefore:

\begin{equation}
    S(\varepsilon)= \{v\}\cup\mathcal{I}^{-}(v).
    \label{eq:scope}
\end{equation}

Some events also modify graph topology.
For newly added edges, reverse impact
sets are evaluated after the change
to capture newly established paths.
For removed nodes or edges, they are
evaluated on both the previous and updated
graphs to include nodes that lose
reachability.

Each event type is bound to the assessment
stages required for its scope.
Events affecting only risk inputs,
such as vulnerability findings or EPSS
updates, trigger risk updates without
additional probing. Discovery and scanning
are executed when deployment or exposure
may have changed, as summarized in
Table~\ref{tab:event-binding}.

\begin{table}[h]
\centering
\providecommand{\toprule}{\hline}
\providecommand{\midrule}{\hline}
\providecommand{\bottomrule}{\hline}
\caption{Event types, their scope, and the stages re-executed
(D~discovery, V~vulnerability scanning, C~compliance, R~risk update).}
\label{tab:event-binding}
\footnotesize
\setlength{\tabcolsep}{3.5pt}
\begin{tabular}{@{}llcccc@{}}
\toprule
Event type & Scope $S(\varepsilon)$ & D & V & C & R \\
\midrule
Node provisioned or observed & node and its neighbors & $\bullet$ & $\bullet$ & $\bullet$ & $\bullet$ \\
Interface change & node and its neighbors & $\bullet$ & $\bullet$ & $\bullet$ & $\bullet$ \\
Node decommissioned & former neighbors & -- & -- & -- & $\bullet$ \\
Configuration change & node & -- & $\bullet$ & $\bullet$ & $\bullet$ \\
New finding or deviation & node and $I^{-}(\mathrm{node})$ & -- & -- & -- & $\bullet$ \\
Exploitation data change & nodes with the vulnerability & -- & -- & -- & $\bullet$ \\
Standard revision & all nodes ($V$) & -- & -- & $\bullet$ & $\bullet$ \\
\bottomrule
\end{tabular}
\end{table}

Events with overlapping scopes arriving
within a coalescing window $T_c$ are merged.
Their scopes and stage sets are combined,
allowing several related changes to be
processed once rather than separately.

Because merging uses set unions,
no event scope or required stage is
discarded, and the merged execution does
not introduce stages absent from its
constituent events. Coalescing may delay
execution by at most $T_c$.

\subsubsection{Incremental Risk Updates}

The local score $R_{\text{asset}}$ is
recomputed for nodes in the event scope
$S(\varepsilon)$. Blast-radius scores
$R_{\text{blast}}$ are recomputed for
the scope and its reverse impact set.

Other scores are retained from the
previous assessment.

This selective update preserves the
outcome of full reassessment under the
stated dependency model. For node $u$,
$R_{\text{asset}}(u)$ depends on its
local findings, while
$R_{\text{blast}}(u)$ depends on its
impact set $\mathcal{I}(u)$ and the
local risks of nodes within that set.

Consequently, the blast-radius score
can change when:

\begin{itemize}
    \item A node in $\mathcal{I}(u)$
    changes its local risk.

    \item A topology or coupling change
    modifies $\mathcal{I}(u)$ or the
    relevant paths and coupling values.
\end{itemize}

Affected sources are included through
reverse impact scoping, using both old
and updated graphs when topology changes.
Thus, incremental updating reduces
reassessment work without intentionally
approximating the resulting risk state.

\subsubsection{Loop Prevention and Periodic Assessment}

Assessment stages may emit further events:
discovery reports observed nodes, scanning
reports findings, and control testing
reports deviations.

Stages execute in the fixed order:

\[
\text{Discovery}
\rightarrow
\text{Scanning}
\rightarrow
\text{Compliance}
\rightarrow
\text{Risk Update}.
\]

To prevent repeated execution, a derived
event can trigger only stages downstream
of the stage that generated it.
For example, a finding generated by scanning
triggers a risk update, not another scan.
Likewise, a node observed during discovery
triggers subsequent assessment stages
without repeating discovery.

Each derived event moves strictly
downstream, so the processing chain for
an external change ends after at most
three derived steps. An example of this is seen in Figure \ref{fig:event-trace} below.

\begin{figure}[h]
\centering
\begin{tikzpicture}
  \node[lbl, anchor=west] at (-0.3,0.95) {$\varepsilon_1$};
  \node[gn] (a1) at (0,0.4) {$a$};
  \node[gn] (b1) at (0.75,0.4) {$b$};
  \node[gn] (c1) at (0.75,-0.4) {$c$};
  \node[gn, insc, subj] (v1) at (1.5,0) {$v$};
  \node[gn] (d1) at (2.25,0.4) {$d$};
  \node[gn] (e1) at (3.0,0.4) {$e$};
  \node[gn] (f1) at (2.25,-0.4) {$f$};
  \foreach \u/\w in {a1/b1, b1/v1, c1/v1, v1/d1, d1/e1, f1/d1}
    \draw[ge] (\u) -- (\w);
  \node[lbl] at (1.5,-0.95) {$S=\{v\}$};
  \node[cell, off]        (D1) at (0.87,-1.45) {D};
  \node[cell, fill=kVuln] (V1) at (1.29,-1.45) {V};
  \node[cell, fill=kComp] (C1) at (1.71,-1.45) {C};
  \node[cell, fill=kRisk, line width=0.9pt, draw=kLine] (R1) at (2.13,-1.45) {R};

  \begin{scope}[xshift=4.15cm]
    \node[lbl, anchor=west] at (-0.3,0.95) {$\varepsilon_2$};
    \node[gn, insc] (a2) at (0,0.4) {$a$};
    \node[gn, insc] (b2) at (0.75,0.4) {$b$};
    \node[gn, insc] (c2) at (0.75,-0.4) {$c$};
    \node[gn, insc, subj] (v2) at (1.5,0) {$v$};
    \node[gn] (d2) at (2.25,0.4) {$d$};
    \node[gn] (e2) at (3.0,0.4) {$e$};
    \node[gn] (f2) at (2.25,-0.4) {$f$};
    \foreach \u/\w in {a2/b2, b2/v2, c2/v2, v2/d2, d2/e2, f2/d2}
      \draw[ge] (\u) -- (\w);
    \node[lbl] at (1.5,-0.95) {$S=\{v,a,b,c\}$};
    \node[cell, off] (D2) at (0.87,-1.45) {D};
    \node[cell, off] (V2) at (1.29,-1.45) {V};
    \node[cell, off] (C2) at (1.71,-1.45) {C};
    \node[cell, fill=kRisk, line width=0.9pt, draw=kLine] (R2) at (2.13,-1.45) {R};
  \end{scope}

  \draw[fb] (V1.south) to[out=-30, in=-150, looseness=0.6] (R2.south);
\end{tikzpicture}
\caption{Example trace on a seven-node graph.}
\label{fig:event-trace}
\end{figure}
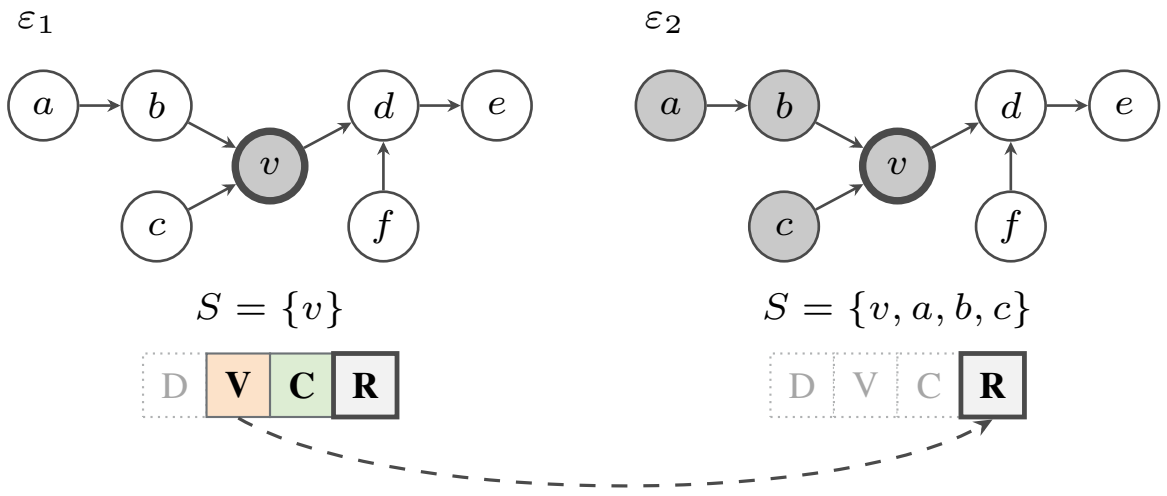

Figure~\ref{fig:event-trace} illustrates
this behavior on a seven-node graph.
Grey nodes indicate the event scope,
the thick border identifies subject $v$,
and the cells below each graph indicate
executed stages: D (discovery),
V (vulnerability scanning),
C (compliance), and R (risk update).
Solid arrows show interaction edges, while
the dashed arrow represents a derived
finding event.

The initial event $\varepsilon_1$ is a
configuration change on node $v$, with
scope $S(\varepsilon_1)=\{v\}$.
Stage binding triggers scanning,
compliance, and risk updating on $v$.

The scan identifies a vulnerability
and emits a new finding event
$\varepsilon_2$. Its scope expands as shown in (\ref{eq:scope_expand}):

\begin{equation}
    S(\varepsilon_2)=
\{v\}\cup\mathcal{I}^{-}(v)
=\{v,a,b,c\},
\label{eq:scope_expand}
\end{equation}

because nodes $a$, $b$, and $c$
can reach $v$ and may therefore
experience changes in blast-radius risk.

The loop guard allows only risk
updating for $\varepsilon_2$, without
further probing. Nodes $d$, $e$,
and $f$ cannot reach $v$, so their
scores remain unchanged.

Not all network changes produce events.
For example, a management service may
be exposed without generating an update
in the operator's management system.
Such changes require new probing
to become visible.

Periodic full sweeps therefore complement
event-driven assessment. Between sweeps,
events maintain the risk state for
reported changes, while periodic
assessments detect unreported changes.

For a sweep period $P$, a silent change
is detected within $P$ plus the duration
of one full sweep, assuming it remains
observable when the sweep occurs.
Reducing $P$ improves detection timeliness
but increases probing overhead.
This trade-off is discussed in
Section~\ref{sec:eval-rq2}.

\section{Evaluation Method}
\label{sec:evaluation}

This section evaluates the proposed framework on a
controlled, containerized mobile network testbed.
The experimental evaluation examines asset discovery,
the contribution of protocol-level evidence and
logical inference to role classification, and
security-control testing and remediation scenarios.
Two network configurations are considered: direct
Diameter peering within one operator and an
interconnect involving two operators, including
routing and border agents. Evaluation criteria
include correctness against predefined ground truth
and conclusive control-test coverage. Event-driven
risk reassessment is examined through an analytical
comparison of reassessment strategies.

\subsection{Experimental Setup}
\label{sec:eval-setup}

The experimental environment, test catalogues, and
injected faults establish a controlled basis for
assessing discovery, security-control testing,
and remediation.

\subsubsection{Testbed}

All experiments use a containerized testbed with
predefined ground truth (Table~\ref{tab:testbed}),
comprising Open5GS v2.7.6 Evolved Packet Core
(EPC) components, freeDiameter~1.5.0 agents,
and srsRAN release~23.11. The eNodeBs use
ZeroMQ-based virtual radio frequency (RF),
without software-defined radio hardware.
Nodes have static addresses. Open5GS realizes
the Packet Data Network Gateway (PGW) through
combined PGW-C+SMF and PGW-U+UPF functions.

\begin{table*}[b]
\centering
\caption{Testbed configurations.}
\label{tab:testbed}
\footnotesize
\renewcommand{\arraystretch}{1.3}
\begin{tabular}{@{}llll@{}}
\toprule
Element & Flat & Interconnect (per operator)
& Interfaces exercised \\
\midrule
HSS, MME, SGW-C/U, PGW-C/U
& Yes & Yes & S6a, S11, S5/S8-C/U, Sxa/Sxb \\ \hline
PCRF & yes & Yes & Gx \\ \hline
DRA & -- & Yes & S6a and Gx relayed \\ \hline
DEA & -- & Yes & Inter-operator S6a \\ \hline
eNodeB & 1 & 1 & S1-MME, S1-U \\ \hline
Diameter peering & Direct, S6a over TLS
& Via DRA and DEA & -- \\ \hline
Roaming & -- & S8 home-routed & S8-C/U \\
\bottomrule
\end{tabular}
\end{table*}

Two configurations vary Diameter signaling routes
and the resulting observable topology:

\begin{itemize}
  \item \textbf{Flat configuration:}
  Consists of a single operator in which Diameter
  endpoints establish direct peer connections,
  with S6a signaling between the MME and HSS
  protected by TLS. It represents small or
  legacy deployments without signaling agents,
  allowing interface edges to be observed directly.

  \item \textbf{Interconnect configuration:}
  Consists of two operators connected through
  an inter-operator network, following the
  interconnect architecture assumed by
  GSMA FS.19~\cite{gsma_fs19}.
  Its main characteristics are:

  \begin{itemize}
    \item Within each operator, a Diameter Routing
    Agent (DRA) acts as the sole peer of local nodes,
    preventing direct peering between endpoints.

    \item A Diameter Edge Agent (DEA) serves as the
    operator's Diameter signaling boundary and is the
    only Diameter agent connected to the inter-operator
    network.

    \item Roaming follows the S8 home-routed model,
    so GTP-C and GTP-U traffic from the visited
    SGW reaches the home PGW across the operator
    boundary. This exposes Diameter and GTP
    signaling on the interconnect, corresponding
    to security concerns addressed by FS.19
    and FS.20~\cite{gsma_fs20}.

    \item Interconnect filtering is configured according
    to the experimental scenario, with both as-built
    and hardened configurations considered.
    Each operator uses a separate UE address pool,
    allowing the serving PGW to be identified
    from the UE address.
  \end{itemize}
\end{itemize}

Compliance, fault-injection, and remediation
experiments use the interconnect configuration,
where FS.19 and FS.20 apply
~\cite{gsma_fs19,gsma_fs20}.

A mock network management system provides the
inventory for each configuration, deliberately
omitting one node and retaining one
decommissioned-node record to evaluate the
discrepancies described in
Section~\ref{subsec:knowledge_base}.

\subsubsection{Evaluation Catalogues}
\label{sec:eval-catalogues}

The evaluation instantiates the control and
remediation catalogues described in
Sections~\ref{subsec:compliance_aware_risk_scoring}
and~\ref{subsec:remediation_rec}, respectively.

The interconnect evaluation considered
13 executable security control test cases
derived from GSMA FS.19 and FS.20.
Table~\ref{tab:compliance-controls}
summarizes the relevant security controls
and their applicable interfaces. The table
describes the control catalogue rather than
the distribution of the executed test cases.

Three additional controls derived from
3GPP TS~33.401 for S1 and X2 interfaces
are included in the catalogue but were
not covered by executable tests in the
current evaluation. These controls are
therefore reported as \emph{not assessed}.
Coverage ratios for the entire catalogue are not
reported because the total applicable
control counts have not yet been verified.

\begin{table*}[!h]
\centering
\caption{Security control types considered in the evaluation.}
\label{tab:compliance-controls}
\footnotesize
\setlength{\tabcolsep}{3pt}
\begin{tabular*}{\textwidth}{@{\extracolsep{\fill}}l p{2.5cm} p{7cm} p{2cm}@{}}
\toprule
Std. & Clause & The node must refuse\ldots & Interfaces \\
\midrule
FS.19 & \S3.3.4 Low-layer & a request with a spoofed Origin-Realm & S6a, Rx, S9 \\
FS.19 & \S3.3.4 Low-layer & a request without a mandatory AVP & S6a, Rx, S9 \\
FS.19 & \S3.3.4 Low-layer & an unknown AVP with the M-bit set & S6a, Rx, S9 \\
FS.19 & \S3.3.5 Cat.~1 & an Application-Id not allowed on the interface & S6a, Rx, S9 \\
FS.19 & \S3.3.5 Cat.~1 & a Command-Code of another interface & S6a, Rx, S9 \\
FS.19 & \S3.3.5 Cat.~1 & an unallocated Command-Code & S6a, Rx, S9 \\
FS.20 & C.3.3 Cat.~1 & a message type not allowed on the interface & S8-C, S8-U \\
FS.20 & C.3.3 Cat.~1 & an unallocated message type & S8-C, S8-U \\
FS.20 & C.3.3 Cat.~1 & a GTP version inconsistent with the port & S8-C, S8-U \\
33.401 & \S11 Control plane & an S1 Setup outside a protected association & S1-MME \\
33.401 & \S11 Control plane & an X2 Setup outside a protected association & X2-C \\
33.401 & \S12 User plane & a GTP-U packet outside a protected association & S1-U, X2-U \\
\bottomrule
\end{tabular*}
\end{table*}

Test outcomes depend on the configuration
of the assessed node. When a test identifies
a non-compliant configuration, the framework
generates a corresponding remediation
recommendation. Following application of
the recommended fix, the relevant tests
are rerun to verify whether the deviation
has been resolved.

The remediation catalogue contains 23
recommendations in five groups:
Diameter interconnect filtering (7),
GTP and interconnect border filtering (4),
transport security (3), management-plane
hardening (3), and generic fixes covering
patching, exposure restriction, and
authentication hardening (6).

Two recommendations, Category-1 screening and
Origin-Realm anti-spoofing, escalate to a
default-deny filtering baseline at the
interconnect with $\theta_a=1$ and $n_a=2$.
Prioritization uses the default weights of
Section~\ref{subsec:remediation_prioritization}.

\subsection{Discovery Evaluation}
\label{sec:eval-discovery-method}

Asset discovery and role classification are evaluated
against predefined ground truth, considering the
contribution of different evidence layers to
classification performance.

\subsubsection{Ground Truth and Metrics}

Each host in the testbed is assigned a
reference role. The flat configuration
contains seven core network function roles,
while the interconnect configuration contains
nine core and signaling roles per operator,
including the Diameter Routing Agent (DRA)
and Diameter Edge Agent (DEA).
An eNodeB is included separately in each
configuration (Table~\ref{tab:testbed}).

The roles include:

\begin{itemize}
  \item HSS, PCRF, and MME.
  \item SGW-C, SGW-U, PGW-C, and PGW-U.
  \item DRA and DEA (interconnect configuration only).
  \item eNodeB.
\end{itemize}

Hosts running supporting services, such as
the subscriber database and management WebUI,
are labeled \emph{non-telecom}. Because
Open5GS realizes PGW-C and PGW-U through
combined PGW-C+SMF and PGW-U+UPF functions,
classification of PGW-C as SMF or PGW-U
as UPF is considered correct.

The evaluation distinguishes the detection of
telecom hosts from their subsequent role classification:

\begin{itemize}
  \item \textbf{Detection:}
  Detection recall is the fraction of telecom hosts
  in the reference set successfully detected.
  Detection false positives are non-telecom hosts
  incorrectly identified as telecom hosts.

  \item \textbf{Classification:}
  Detected telecom hosts are assigned a specific
  role when supported by sufficient evidence.
\end{itemize}

When evidence is ambiguous, the role classifier
may \emph{abstain} by identifying a telecom
host without assigning a specific role.
Classification performance is assessed using:

\begin{itemize}
  \item \emph{Coverage} =
  detected telecom hosts assigned a role /
  detected telecom hosts.

  \item \emph{Precision} =
  correctly labeled hosts / hosts assigned a role.

  \item \emph{Recall} = correctly detected telecom hosts / telecom hosts in the reference set.

  \item \emph{F1} =
  harmonic mean of precision and recall.
\end{itemize}

Incorrect role assignments to non-telecom
hosts reduce precision, while abstentions on
detected telecom hosts reduce recall
without reducing precision.

Classification performance is interpreted alongside
the corresponding raw counts due to the limited
number of instances per role. The flat configuration
contains seven core network function roles, with one
instance per role. The interconnect configuration
contains nine core and signaling roles per operator,
yielding 18 role instances across two operators,
excluding eNodeBs. Macro-F1 is calculated as the
mean of the F1 scores across individual roles,
including unresolved roles. With only two instances
per role in the interconnect configuration,
individual role scores are particularly sensitive
to classification errors.

Repeated runs assess pipeline stability
rather than serving as additional
independent samples.

\subsubsection{Discovery Evidence Layers}

Discovery evidence is organized into four layers
(Section~\ref{subsec:asset_disc_and_topology_const}).
The ablation experiment evaluates the first three
layers jointly, followed by attribute corroboration
and additional inference using the collected evidence.

\begin{enumerate}
  \item \textbf{L1 Port state:}
  Roles are inferred solely from open
  (port, transport) pairs.

  \item \textbf{L2 Service fingerprinting:}
  Service and version banners narrow
  the candidate roles.

  \item \textbf{L3 Protocol confirmation:}
  Application-layer procedures confirm
  the protocol on each port, including
  S1 Setup, GTP Echo, PFCP Heartbeat,
  and Diameter CER.

  \item \textbf{L4 Attribute corroboration:}
  Returned application-layer attributes
  are used to narrow the candidate roles.
  Examples include Diameter
  Auth-Application-Ids and Origin-Host,
  as well as the MME name in an
  S1 Setup Response.
\end{enumerate}

In the interconnect configuration, HSS,
PCRF, DRA, and DEA share Diameter port
3868. Port state alone cannot distinguish
these roles.

Capabilities-Exchange attributes narrow
the candidates, while interconnect visibility
helps distinguish DEA from DRA:

\begin{itemize}
  \item HSS advertises S6a
  (Auth-Application-Id 16777251).

  \item PCRF advertises Gx
  (Auth-Application-Id 16777238).

  \item DRA and DEA advertise the Diameter
  relay application (0xFFFFFFFF).

  \item DEA additionally answers on the
  inter-operator network.
\end{itemize}

\subsection{Security Control Evaluation}
\label{sec:eval-controls}

This subsection examines security-control testing
and the detection of deviations from applicable
requirements, including their attribution to the
affected control and node. The selected test cases
and defined fault scenarios are summarized in
Tables~\ref{tab:compliance-controls}
and~\ref{tab:faults}, respectively.

\subsubsection{Procedure}
The testing procedure is described in terms of
the assessed network configurations, testing
vantage points, and execution conditions.

\paragraph{Configurations}
The two interconnect borders differ in what they can
enforce, so they are assessed differently. MNO~1's DEA
is a standard Diameter edge agent that routes S6a
toward the HSS and performs no Category-0/1 message
screening of its own. The FS.19 cases therefore
characterise an \emph{as-built} interconnect edge, in
which any filtering observed is performed by the HSS
behind the DEA rather than at the border. At the S8
border, a screening function on MNO~1's PGW-C and PGW-U
enforces the FS.20 Category-1 whitelist. The FS.20 cases
start from this \emph{hardened} configuration, and each
of the fault scenarios FI-07--FI-09 relaxes exactly one
of its rules. Forwarding behavior at both borders is
recorded through Diameter message tracing at the DEA
and per-rule packet counters at the S8 screening
function. These observations provide ground truth on
whether a test message crossed the border,
independently of the response.

\paragraph{Vantage point}
The test system acts as an MNO~2 peer: its Diameter
identity is a listed peer of the DEA, and its address is
on the S8 whitelist, so that message-level cases are not
discarded by connection or source filtering alone.
source-address filtering (FI-06)
requires a second, non-whitelisted vantage point, while
forwarding of packets with an unknown TEID (FI-10) and of
nested GTP packets (FI-11) requires a user-plane sink
behind the PGW-U to observe whether they are forwarded.


\paragraph{Runs}
The baseline evaluation comprises 13 security
control test cases, each executed three times,
resulting in 39 executions. The FS.19 cases
are assessed against the as-built Diameter
configuration, while the FS.20 cases are
assessed against the hardened S8 configuration.

For fault scenarios FI-07--FI-09, additional
executions are performed after injecting the
corresponding fault and after restoring the
affected screening rule. Each condition is
tested three times. These additional runs
are separate from the 39 baseline executions.

Because the testbed is deterministic, repeated
runs are used to identify unstable verdicts
rather than treated as independent samples.

\subsubsection{Metrics}

\begin{itemize}
  \item \textbf{False positives:} non-compliant
  statuses on the hardened S8 baseline.
  \item \textbf{Detection:} for each scenario, a fault is
  \emph{detected} if at least one expected case
  (Table~\ref{tab:faults}) is non-compliant;
  \emph{masked} if the expected cases are compliant
  although the forwarding log shows that the test
  message crossed the border, because the network
  function behind it discarded the message;
  \emph{not assessed} if the expected cases are
  inconclusive, not exercised, or have no probe in the
  testbed; and \emph{missed} otherwise.
  \item \textbf{Unexpected deviations:} controls reported as
  non-compliant other than those expected for the
  scenario.
  \item \textbf{Coverage:} conclusive cases out of all
  cases of each control on each interface
  (Section~\ref{sec:compliance-verdicts}).
  \item \textbf{Remediation:} whether the recommendation
  generated for a recorded deviation belongs to the
  expected group and whether escalation follows
  Equation~\eqref{eq:remediation-escalation}.
\end{itemize}

\subsubsection{Fault Injection}

Table~\ref{tab:faults} presents 12 labeled
fault-injection scenarios (FI-01--FI-12)
covering telecom security-control deviations
and host weaknesses. These scenarios are
distinct from the 13 security-control test
cases summarized in
Table~\ref{tab:compliance-controls}.

The fault scenarios define deviations from
the applicable security requirements.
Where a fault requires disabling an existing
protection, a hardened configuration serves
as the reference state. The as-built Diameter
assessment and the hardened S8 assessment
remain separate experimental configurations.

\begin{table}[h]
\centering
\caption{Defined fault scenarios and affected requirements.}
\label{tab:faults}
\footnotesize
\setlength{\tabcolsep}{4pt}
\renewcommand{\arraystretch}{1.3}
\begin{tabular}{@{}lp{3.2cm}lp{2.4cm}@{}}
\toprule
ID & \raggedright Fault & Where
& \raggedright Requirement violation \tabularnewline
\midrule
FI-01 & \raggedright Request with spoofed
Origin-Realm accepted & DEA
& \raggedright FS.19 low-layer:
anti-spoofing \tabularnewline
FI-02 & \raggedright Connection (CER)
from an unknown peer accepted & DEA
& \raggedright FS.19 connection
establishment \tabularnewline
FI-03 & \raggedright Malformed request accepted
(missing mandatory or unknown M-bit AVP)
& DEA & \raggedright FS.19 low-layer:
message format \tabularnewline
FI-04 & \raggedright Application or command
not permitted on the interface accepted
& DEA & \raggedright FS.19 Category~1 \tabularnewline
FI-05 & \raggedright Inter-operator Diameter link
without IPsec/TLS & DEA--DEA
& \raggedright FS.19 transport security \tabularnewline
FI-06 & \raggedright GTP from a peer outside
the roaming whitelist accepted & S8
& \raggedright FS.20 low-layer
filtering \tabularnewline
FI-07 & \raggedright Message type not permitted
on S8 accepted & S8
& \raggedright FS.20 Category~1 \tabularnewline
FI-08 & \raggedright Unknown or reserved message
type accepted & S8
& \raggedright FS.20 Category~1 \tabularnewline
FI-09 & \raggedright GTP version inconsistent
with the port accepted & S8
& \raggedright FS.20 Category~1 \tabularnewline
FI-10 & \raggedright User-plane packet with
an unknown TEID forwarded & S8-U
& \raggedright FS.20 plausibility:
GTP-U pinhole \tabularnewline
FI-11 & \raggedright GTP-in-GTP encapsulation
not filtered & S8-U
& \raggedright FS.20 plausibility:
nested GTP \tabularnewline
FI-12 & \raggedright Host weaknesses:
exposed management ports, outdated image
with a KEV-listed CVE, default credentials
& Core NFs & \raggedright Host
hardening \tabularnewline
\bottomrule
\end{tabular}
\end{table}

Each scenario specifies a security control
deviation or host weakness and identifies
the corresponding requirement. The scenarios
provide a structured basis for fault detection
and remediation verification. Their definition
does not imply that all scenarios were
experimentally executed or that their
remediation outcomes were verified.

The scenarios cover three groups:

\begin{itemize}
  \item \textbf{Diameter (FI-01--FI-05):}
  Border filtering, connection establishment,
  and transport security issues associated with
  GSMA FS.19~\cite{gsma_fs19}.

  \item \textbf{GTP (FI-06--FI-11):}
  S8 filtering, message validation, and
  user-plane plausibility issues associated
  with GSMA FS.20~\cite{gsma_fs20}.

  \item \textbf{Host (FI-12):}
  Exposed management ports, an outdated image
  containing a KEV-listed vulnerability,
  and default credentials.
\end{itemize}

\subsection{Reassessment Evaluation}
\label{sec:eval-reassessment-method}

The proposed event-driven reassessment
(Section~\ref{subsec:event_driven_assessment})
is compared analytically with three alternatives
and illustrated through a roaming interconnect scenario.
Strategies are assessed against
three requirements:

\begin{itemize}
  \item \textbf{Currency:}
  Risky changes are reflected soon after
  occurrence, including effects on nodes
  that have not changed.

  \item \textbf{Low intrusiveness:}
  Probes target only nodes requiring
  reassessment, particularly critical
  signaling functions such as HSS, DRA,
  and DEA. Partner nodes are not probed
  by the proposed system.

  \item \textbf{Bounded detection delay:}
  Changes without corresponding events
  are detected within a known bound
  through periodic assessments.
\end{itemize}

The risk picture comprises the
\emph{top-three priority set}, containing
nodes with the highest $R_{\text{blast}}$,
and the \emph{high-risk source set},
containing nodes satisfying
$\text{HighRisk}(u)$
(Section~\ref{subsec:exploit_scoring_and_risk_prop}).

The risk picture is considered
\emph{accurate} when both sets match
those obtained through full reassessment
immediately after a change.

\subsubsection{Reassessment Strategies}

All four strategies use the same risk model
but differ in probe scope, stage execution,
and timing.

Let $V_1$ be the operator's own nodes.
Partner networks are represented by the
external node $x_P$
(Equation~\eqref{eq:compliance-partner}).

\begin{itemize}
  \item \textbf{Periodic audit:}
  All assessment stages run on every node
  in $V_1$ every period $P$.
  Events are ignored.

  \item \textbf{Changed node only:}
  Every event triggers all stages on its
  subject node, wherever that node is
  located. This represents event-triggered
  scanning without impact scoping.

  \item \textbf{Full per event:}
  Every event triggers all stages
  on every node in $V_1$.

  \item \textbf{Proposed system:}
  Each event triggers only the stages
  bound to its type
  (Table~\ref{tab:event-binding})
  over its scope $S(\varepsilon)$,
  with probing restricted to nodes in $V_1$.
  Periodic sweeps are performed every $P$.
\end{itemize}

\section{Results}
\label{sec:results}

The evaluation examines the framework’s performance in asset discovery, role classification, and security control testing, complemented by an analytical comparison of reassessment strategies.

\subsection{Asset Discovery and Role Classification}
\label{subsubsec:discovery-ablation}

Role identification in the discovery component is evaluated through
cumulative stages of evidence collection and inference.
Protocol presence alone (layers L1--L3: port state, service
fingerprinting, and protocol confirmation) is insufficient to distinguish
several roles in the interconnect testbed: the control-plane Diameter
functions (HSS, PCRF, DRA, DEA) share Diameter port 3868, and the
GTP functions share GTP-C or GTP-U. Within the evaluated role set,
L1--L3 uniquely identify only the MME through S1AP.
The remaining stages add per-node attribute corroboration (Layer~L4),
cross-protocol fusion, and topological deduction.

Table~\ref{tab:discovery-ablation} reports the cumulative
effect of each stage across 18 role instances from both
operators. Detection recall remains $1.00$ with zero
false positives, and classification precision remains
$1.00$ across all stages. The number of resolved reference
roles increases from one to seven out of nine, with
macro-F1 increasing from $0.111$ to $0.778$ as additional
evidence reduces classification abstention.

\begin{table*}[!h]
\centering
\caption{Cumulative role-classification ablation
on the interconnect testbed.}
\label{tab:discovery-ablation}
\small
\setlength{\tabcolsep}{4pt}
\begin{tabular}{llcccc}
\toprule
\textbf{Stage} &
\textbf{Evidence added} &
\textbf{Roles} &
\textbf{Correct instances} &
\textbf{Cov.} &
\textbf{Macro-F1} \\
\midrule
Transport
& Port/service/protocol presence
& 1/9 & 2/18 & 0.11 & 0.111 \\

+\,Attribute
& Diameter attributes and interconnect visibility
& 5/9 & 10/18 & 0.56 & 0.556 \\

+\,Cross-protocol
& Cross-protocol fusion
& 6/9 & 12/18 & 0.67 & 0.667 \\

+\,Rule-based
& Candidate elimination (SGW-C)
& 7/9 & 14/18 & 0.78 & 0.778 \\
\bottomrule
\end{tabular}
\end{table*}

Table~\ref{tab:role-classification} presents
the final classification outcomes for each
reference role. Of the 18 evaluated instances,
14 were correctly classified and four remained
unresolved. No incorrect role assignments were
observed.

\begin{table}[h]
\centering
\caption{Final role-classification outcomes
on the interconnect testbed.}
\label{tab:role-classification}
\footnotesize
\begin{tabular}{lrrr}
\toprule
\textbf{Role} &
\textbf{Instances} &
\textbf{Correct} &
\textbf{Abstained} \\
\midrule
MME   & 2 & 2 & 0 \\
HSS   & 2 & 2 & 0 \\
PCRF  & 2 & 2 & 0 \\
DRA   & 2 & 2 & 0 \\
DEA   & 2 & 2 & 0 \\
PGW-C & 2 & 2 & 0 \\
SGW-C & 2 & 2 & 0 \\
SGW-U & 2 & 0 & 2 \\
PGW-U & 2 & 0 & 2 \\
\midrule
Total & 18 & 14 & 4 \\
\bottomrule
\end{tabular}
\end{table}

\paragraph{Transport presence (Layers~L1--L3).}
Transport-level evidence confirms \emph{which} protocols each node speaks but
cannot separate roles that share them. Only the MME is uniquely identified (by
S1AP), giving coverage $0.11$ and macro-F1 $0.111$ (classification
$F_1 = 0.20$). This result motivates the higher layers rather than standing as
a usable classifier.

\paragraph{Attribute corroboration (Layer~L4).}
Actively completing a Diameter Capabilities Exchange and reading the peer's
Auth-Application-Ids separates the four control-plane roles that protocol
presence collapses: S6a/Cx/Sh/S13 identify the HSS, Gx/Rx the PCRF, the Relay
application a Diameter agent, and a relay that is additionally reachable on the
inter-operator network the DEA (versus the intra-PLMN DRA). This resolves HSS,
PCRF, DRA, and DEA, lifting coverage to $0.56$ and macro-F1 to $0.556$
($F_1 = 0.71$) at unchanged precision.

\paragraph{Cross-protocol fusion.}
Within the evaluated configuration, combined Diameter and GTP evidence
distinguishes the PGW-C/SMF from the HSS and PCRF. This cross-protocol
rule resolves the PGW-C/SMF role that attribute-based reasoning left
ambiguous, raising coverage to $0.67$ and macro-F1 to $0.667$
($F_1 = 0.80$).

\paragraph{Topological deduction.}
The final stage applies rule-based deduction
to the remaining candidate roles. Within the
evaluated configuration, the SGW-C is identified
using the observed protocol characteristics
and the previously resolved PGW-C role.
This increases the number of correctly
identified roles to seven out of nine,
achieving classification coverage of $0.78$
and macro-F1 of $0.778$.

\paragraph{Remaining ambiguity and scope.}
The two unresolved roles, SGW-U and PGW-U, have per-role $F_1 = 0.00$.
Both present GTP-U in the evaluated configuration and remain
indistinguishable using the signaling evidence collected. Additional
evidence of user-plane connectivity, such as SGi/N6 egress behavior
during an active data bearer, could support their distinction.
This remains future work. The reported macro-F1 of $0.778$
therefore reflects the classification performance achieved using
the available evidence. Precision remains $1.00$ because the
classifier abstains on the unresolved roles rather than assigning
unsupported labels.

\subsection{Security Control Testing}

All 13 security control test cases were executed
three times, resulting in 39 baseline executions.
All executions produced conclusive verdicts,
indicating that each execution was classified
as either compliant or non-compliant.

Twelve of the 13 cases produced consistent
verdicts across their three executions.
The remaining identity-spoofing case exhibited
inconsistent behavior, with one accepted
request and two silent drops. Under the
verdict aggregation rules described in
Section~\ref{sec:compliance-verdicts},
the observed acceptance establishes a
non-compliant outcome despite the two
compliant executions.

On the hardened S8 baseline, none of the
18 GTP executions was classified as
non-compliant. The Diameter and GTP results
characterize different baseline configurations
and are therefore not directly comparable.

\subsection{Reassessment Strategy Comparison}
\label{sec:eval-rq2}

The reassessment strategies are compared in terms
of probing scope, assessment timeliness, and risk-state
accuracy. Their behavior is further illustrated
through a roaming partner onboarding scenario.

\subsubsection{Analytical Comparison}

Table~\ref{tab:strategy-comparison}
compares the strategies' coverage
and probing behavior.

\begin{table*}[h]
\centering
\caption{Reassessment strategy comparison.}
\label{tab:strategy-comparison}
\footnotesize

\begin{tabular}{@{}
p{3.6cm}p{3.1cm}p{3.1cm}p{3.1cm}p{3.6cm}@{}}
\toprule
\raggedright Property
& \raggedright Periodic audit
& \raggedright Changed node only
& \raggedright Full per event
& \raggedright Proposed system
\tabularnewline
\midrule

\raggedright Reported change reflected
& \raggedright during the next audit
& \raggedright when the event is processed
& \raggedright when the event is processed
& \raggedright when the event is processed
\tabularnewline

\raggedright Silent change reflected
& \raggedright during the next audit
& \raggedright if a subsequent event triggers
reassessment of the affected node
& \raggedright during the next event-triggered
full reassessment
& \raggedright during a relevant scoped reassessment
or the next periodic sweep
\tabularnewline

\raggedright Nodes probed per event
& \raggedright none ($|V_1|$ every $P$)
& \raggedright 1, all stages
& \raggedright $|V_1|$, all stages
& \raggedright at most $|S(\varepsilon)\cap V_1|$,
bound stages only
\tabularnewline

\raggedright Probes for risk-only events
(new finding, exploitation data)
& \raggedright none
& \raggedright 1 node, all stages
& \raggedright $|V_1|$, all stages
& \raggedright none
\tabularnewline

\raggedright Re-probes affected nodes
other than the subject
& \raggedright at the next audit
& \raggedright no
& \raggedright yes
& \raggedright yes, within $S(\varepsilon)$
\tabularnewline

\raggedright Probes nodes in partner networks
& \raggedright no
& \raggedright yes, if the subject is a partner node
& \raggedright no
& \raggedright no
\tabularnewline

\bottomrule
\end{tabular}
\end{table*}

A periodic audit reflects changes during
the next assessment, subject to their observability
and assessment execution time.
Strategies triggered by events update after
processing each reported event.
Reducing $P$ improves audit timeliness
but increases probing across the full network
approximately in proportion to $1/P$.
Full reassessment per event provides timely updates
for reported events but runs every
assessment stage across all nodes in $V_1$.

Changed-node-only reassessment reduces
the scope but runs all stages even for
risk-only changes, such as a vulnerability
entering the KEV catalogue. The proposed system avoids unnecessary
probing through stage binding and limits
the remaining execution through impact scoping.

Adding a roaming partner may require
reassessment of the operator's border
node, even when the event concerns
a partner node. While changed-node-only
assessment fails to capture this dependency,
impact scoping accounts for it by including
affected neighboring nodes in the reassessment.

Changed-node-only assessment may probe
nodes in partner networks that the operator
is not authorized to test. The proposed
system restricts probing to $V_1$
and represents partner networks through
$x_P$, avoiding probing of partner nodes.

An unreported change may be detected incidentally
when a subsequent event triggers reassessment
of the affected node. However, purely event-driven
strategies provide no guaranteed detection bound
when no relevant events occur.

Periodic audits and the periodic sweeps of the
proposed system provide a scheduled mechanism
for detecting such changes. For the same period
$P$, the detection bound includes the waiting
time until the next assessment and its execution
duration, assuming the change remains observable.

\subsubsection{Scenario: Onboarding a Roaming Partner}

The illustrative interconnect scenario follows MNO~1
as it onboards MNO~2, involving new
Diameter and GTP peers, interoperability
tests, temporary filtering changes,
and one unreported configuration change. The scenario is analytical and is used to
illustrate the behavior of the reassessment
strategies under a predefined sequence of events.
It does not represent an additional executed
testbed experiment.

The detailed sequence of roaming partner
onboarding events is presented in
Table~\ref{tab:scenario} in
Appendix~\ref{app:roaming-scenario}.
Table~\ref{tab:scenario-strategies}
compares the four reassessment strategies
across these events, highlighting
differences in probing requirements
and the accuracy of the resulting risk state.

Here, \emph{stale} indicates that the
risk state does not reflect all relevant
changes, while \emph{potentially stale}
indicates that dependencies may not have
been fully updated. No periodic sweep is
assumed between $t_3$ and $t_5$.

\begin{table*}[h]
\centering

\caption{Probing and risk-state status across scenario steps.}
\label{tab:scenario-strategies}
\footnotesize

\begin{tabular}{@{}
lp{3.3cm}p{3.6cm}p{3.1cm}p{3.6cm}@{}}
\toprule
Step
& \raggedright Periodic audit
& \raggedright Changed node only
& \raggedright Full per event
& \raggedright Proposed system
\tabularnewline
\midrule

$t_0$
& \raggedright None; stale
& \raggedright MNO~2's DEA and SGW
(partner nodes); own DEA unverified
& \raggedright All of $V_1$; accurate
& \raggedright MNO~1's DEA and SGW;
accurate
\tabularnewline

$t_1$
& \raggedright None; stale
& \raggedright DEA, all stages;
upstream risk state stale
& \raggedright All of $V_1$; accurate
& \raggedright DEA, scanning and
compliance; accurate after risk update
\tabularnewline

$t_2$
& \raggedright None; stale
& \raggedright HSS, all stages;
upstream risk potentially stale
& \raggedright All of $V_1$; accurate
& \raggedright No probes; accurate
after scoped risk update
\tabularnewline

$t_3$
& \raggedright None; stale
& \raggedright None; stale
& \raggedright None; stale
& \raggedright None; stale
\tabularnewline

$t_4$
& \raggedright None; stale
& \raggedright DEA, all stages;
S8 deviation remains undetected
& \raggedright All of $V_1$;
accurate after full reassessment
& \raggedright DEA, scanning and
compliance; S8 deviation remains
undetected until the next sweep
\tabularnewline

$t_5$
& \raggedright None; stale
& \raggedright No probes;
S8 deviation remains undetected
& \raggedright All of $V_1$; accurate
& \raggedright No probes;
S8 deviation remains undetected
until the next sweep
\tabularnewline

\bottomrule
\end{tabular}
\end{table*}

For the five reported events
($t_0$, $t_1$, $t_2$, $t_4$, and $t_5$),
the proposed system probes two local
nodes at $t_0$, one at $t_1$ and $t_4$,
and none at $t_2$ or $t_5$.
Full per-event reassessment probes
all of $V_1$ five times.

Changed-node-only assessment may
probe unauthorized partner nodes
at $t_0$ while leaving MNO~1's
border unverified, and unnecessarily
rescans the HSS at $t_2$.

In the illustrated event sequence, full per-event
reassessment detects the silent change introduced
at $t_3$ during reassessment at $t_4$.
For the proposed system, the change remains
undetected until the next periodic sweep.

\begin{figure}[h]
\centering
\definecolor{kComp}{HTML}{DDEDD3}
\definecolor{kEdge}{HTML}{6D7276}
\definecolor{kThin}{HTML}{B0B2B3}
\definecolor{kLine}{HTML}{4A4A4A}
\definecolor{kScope}{HTML}{C9C9C9}
\tikzset{
  jn/.style={draw=kLine, line width=0.5pt, fill=white, rounded corners=1.5pt,
             font=\scriptsize, minimum width=8.5mm, minimum height=4.6mm,
             inner sep=1pt},
  jx/.style={jn, dashed, rounded corners=4pt},
  jin/.style={fill=kScope},
  jdev/.style={line width=1.4pt},
  jge/.style={-{Stealth[length=2.5pt,width=2.4pt]}, line width=0.5pt, draw=kLine},
  jnt/.style={jge, densely dotted},
  jtr/.style={jge, line width=1.1pt},
  jlbl/.style={font=\scriptsize, align=center},
  jdep/.style={font=\tiny, text=black!60, anchor=west, inner sep=1pt},
  jdom/.style={draw=kThin, dashed, rounded corners=3pt, inner sep=1.4mm},
}
\begin{tikzpicture}
  \node[jlbl, anchor=west] at (-0.15,3.15) {before $t_1$};
  \node[jx]  (xA)    at (1.2,2.55) {$x_P$};
  \node[jn]  (deaA)  at (1.2,1.65) {DEA};
  \node[jn]  (draA)  at (1.2,0.85) {DRA};
  \node[jn]  (hssA)  at (0.15,0)   {HSS};
  \node[jn]  (mmeA)  at (1.2,0)    {MME};
  \node[jn]  (pcrfA) at (2.25,0)   {PCRF};
  \begin{scope}[on background layer]
    \node[jdom, fit=(deaA)(hssA)(pcrfA)] (domA) {};
  \end{scope}
  \node[jdep, anchor=north west] at (domA.north west) {MNO~1};
  \draw[jnt] (xA) -- (deaA) node[midway, right, jlbl] {$C<\tau_C$};
  \foreach \u/\w in {deaA/draA, draA/hssA, draA/mmeA, draA/pcrfA}
    \draw[jge] (\u) -- (\w);
  \node[jlbl] at (1.2,-0.75) {$I(x_P)=\emptyset$};

  \begin{scope}[xshift=4.15cm]
    \node[jlbl, anchor=west] at (-0.15,3.15) {after $t_1$ (F4)};
    \node[jx]                  (xB)    at (1.2,2.55) {$x_P$};
    \node[jn, jin, jdev]       (deaB)  at (1.2,1.65) {DEA};
    \node[jn, jin]             (draB)  at (1.2,0.85) {DRA};
    \node[jn, jin]             (hssB)  at (0.15,0)   {HSS};
    \node[jn, jin]             (mmeB)  at (1.2,0)    {MME};
    \node[jn, jin]             (pcrfB) at (2.25,0)   {PCRF};
    \begin{scope}[on background layer]
      \node[jdom, fit=(deaB)(hssB)(pcrfB)] (domB) {};
    \end{scope}
    \node[jdep, anchor=north west] at (domB.north west) {MNO~1};
    \draw[jtr] (xB) -- (deaB) node[midway, right, jlbl] {$C'=\tau_C$};
    \foreach \u/\w in {deaB/draB, draB/hssB, draB/mmeB, draB/pcrfB}
      \draw[jge] (\u) -- (\w);
    \node[jdep] at (2.95,1.65) {$d=1$};
    \node[jdep] at (2.95,0.85) {$d=2$};
    \node[jdep] at (2.95,0) {$d=3$};
    \node[jlbl] at (1.2,-0.75) {$|I(x_P)|=5$};
  \end{scope}
\end{tikzpicture}
\caption{Impact of disabling Category-1 screening at the MNO~1 border on edge traversability and blast radius at step~$t_1$ of the scenario.}
\label{fig:border-traversal}
\end{figure}
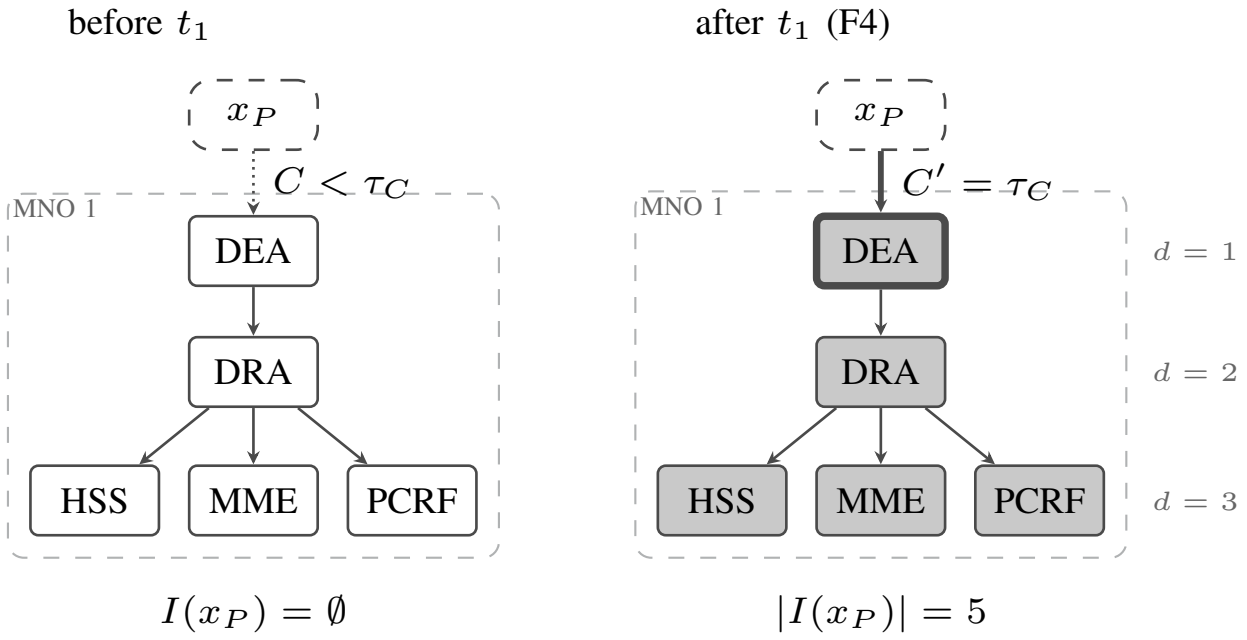

Figure~\ref{fig:border-traversal}
illustrates step~$t_1$.
The external node $x_P$ represents
an untrusted partner network assigned
assumed high risk, as expressed in
Equation~\eqref{eq:external-risk}:

\begin{equation}
R_{\text{asset}}(x_P)
=R_{\text{ext}}\ge\tau_R.
\label{eq:external-risk}
\end{equation}

This is a modeling assumption,
not a verified compromise.

Before $t_1$, Category-1 screening
keeps the border coupling below
$\tau_C$, making the edge
non-traversable (dotted) and
$\mathcal{I}(x_P)$ empty.

Disabling screening (FI-04, thick border)
raises coupling to $\tau_C$
(Equation~\eqref{eq:compliance-coupling}),
making the edge traversable.

The impacted set then includes
the DEA and downstream nodes (grey),
increasing $R_{\text{blast}}(x_P)$
without probing those nodes.

The proposed system identifies
the exposure after testing the DEA,
whereas a periodic audit waits
for its next scheduled run.

\section{Discussion and Limitations}
\label{subsec:eval-limitations}

The evaluation was conducted on a controlled
testbed with predefined network configurations
and a limited set of open-source network
functions. The discovery ablation was conducted
on 18 network function instances. Consequently,
the reported classification performance reflects
the evaluated roles and deployment rather than
the full diversity of telecom network functions.
Quantitative topology reconstruction accuracy
was not evaluated separately.

The reported security control results cover
13 test cases executed three times each,
yielding 39 baseline executions. The as-built
Diameter configuration and hardened S8
configuration represent different experimental
conditions and should not be directly compared.
Although 12 fault scenarios were defined,
their complete fault-injection and remediation
verification outcomes are not reported.
Consequently, the available results do not
establish comprehensive fault detection or
remediation effectiveness.

The risk scores represent modeled security
exposure and potential downstream impact
rather than confirmed compromise.
The design parameters, including exposure
weights, coupling thresholds, and propagation
decay, require empirical calibration and
sensitivity analysis.

Further validation is required across larger
and more heterogeneous mobile network
deployments, commercial network functions,
realistic signaling traffic, operator-specific
security policies, and different network
configurations.

The reassessment strategy comparison is
analytical and illustrates the potential
benefits of impact scoping and stage binding.
It does not constitute a measured performance
comparison across live deployments.

\section{Conclusion and Future Work}
\label{sec:conclusion}

This paper presented a knowledge-based framework for
topology-aware security assurance in heterogeneous
mobile networks. The framework integrates protocol-aware
asset discovery, infrastructure and telecom-specific
vulnerability assessment, risk propagation, and
deterministic remediation through a shared, evolving
knowledge base. FOL rules combine
network and signaling observations to classify assets,
identify their communication relationships, and
determine applicable security controls. Vulnerability
severity, exploitation information, and signaling test
results are incorporated into local asset risk scores,
while graph reachability and interface coupling are
used to estimate potential downstream impact. The
framework further links security-control deviations
to risk updates and remediation actions, supporting
traceable decisions and event-driven reassessment.

The framework was evaluated using a controlled,
containerized mobile network testbed based on
Open5GS, freeDiameter, and srsRAN.
In the interconnect configuration, all
18 evaluated network function instances were
detected, of which 14 were correctly classified.
Seven of nine reference roles were resolved,
achieving a classification precision of 1.00
among assigned roles and a macro-F1 score of
0.778.

The security control evaluation included 13
test cases, each repeated three times, yielding
39 conclusive baseline executions.
The experimental design also defined 12
fault scenarios covering Diameter and GTP
security control deviations and host weaknesses,
while the remediation catalogue contained
23 recommendations organized into five groups.

An analytical comparison of four reassessment
strategies illustrated how impact scoping and
stage binding can reduce unnecessary probing
following reported changes. Periodic assessments
complement this approach by enabling the detection
of unreported changes.

Future work will focus on two directions.
The first is \textbf{Risk-Aware Remediation
Prioritization}, which will explore optimization
methods that consider the expected reduction
in propagated network risk, remediation effort,
and operational constraints when prioritizing
security actions.

The second is \textbf{Automated Configuration
Guidance and Actuation}, which will extend
deterministic remediation recommendations with
validated vendor-specific configuration guidance,
including command-line configurations, Ansible
playbooks, and Kubernetes Helm values. Operator
review and verification after remediation will
be preserved to support reliable decisions.

\appendices
\section{Illustrative Local Asset Risk Calculation}
\label{app:local-risk-example}

The following example demonstrates local risk scoring
for an AMF node in a 5G core.

Consider an AMF node $u$ with the following telemetry:

\begin{itemize}
    \item \textbf{Host telemetry:}
    $P(u)=2$ exposed host ports
    (SSH and HTTPS management).

    \item \textbf{Telecom telemetry:}
    $I(u)=3$ signaling interfaces
    (N1, N2, and N11), with
    $M(u)=30$ distinct exposed message
    types across the considered interfaces.

    \item \textbf{Host vulnerabilities:}
    A hypothetical KEV-listed vulnerability
    with CVSS $=7.5$ and EPSS $=0.82$.

    \item \textbf{Signaling telemetry:}
    $L_{\text{spoof}}=0.02$,
    $L_{\text{state}}=0.01$, and
    $L_{\text{priv}}=0.05$.

    \item \textbf{Asset criticality:}
    $A_{\text{crit}}(u)=1.0$ for a
    Tier-1 core network function.
\end{itemize}

The exposure weights are calculated from the operational inputs:

\begin{equation*}
E_{\text{infra}}=\frac{2}{10}=0.20
\end{equation*}

\begin{equation*}
E_{\text{telecom}}
=\frac{2(3)+0.5(30)}{50}
=\frac{21}{50}=0.42
\end{equation*}

\begin{equation*}
w_{\text{infra}}
=\frac{0.20}{0.20+0.42}
\approx0.3226
\end{equation*}

\begin{equation*}
w_{\text{telecom}}
=\frac{0.42}{0.20+0.42}
\approx0.6774
\end{equation*}

Because the illustrative vulnerability is assumed to be KEV-listed,
$e(k)=1.0$; the infrastructure sub-score is:

\begin{align*}
R_{\text{infra}}
&=100\left(0.4\frac{7.5}{10}
+0.6(1.0)\right)\\
&=100(0.300+0.600)=90.00.
\end{align*}

The signaling failure rates determine the telecom sub-score:

\begin{align*}
R_{\text{telecom}}
&=100\left(
\frac{3(0.02)+2(0.01)+0.05}{6}
\right)\\
&=100\left(\frac{0.13}{6}\right)
\approx2.17.
\end{align*}

Finally, the combined local asset risk is:

\begin{align*}
R_{\text{asset}}
&=(0.3226(90)+0.6774(2.17))(1.0)\\
&\approx30.50.
\end{align*}

Since $R_{\text{asset}}=30.50<70.0$,
the high-risk gate is not triggered.
If the spoofing failure rate increases to
$L_{\text{spoof}}=0.50$, while the other
rates remain unchanged,
$R_{\text{telecom}}$ increases to $26.17$
and $R_{\text{asset}}$ to approximately $46.76$.

\section{Roaming Partner Onboarding Scenario}
\label{app:roaming-scenario}

This appendix provides the detailed sequence
of events used in the reassessment strategy
comparison presented in
Section~\ref{sec:eval-reassessment-method}.
The scenario covers the onboarding of a
roaming partner, changes to interconnect
filtering, vulnerability information updates,
and an unreported configuration change.

Table~\ref{tab:scenario} describes the
operational changes, their event sources,
and the corresponding effects on the
network risk state.

\begin{table*}[h]
\centering
\caption{Roaming partner onboarding scenario (MNO 1).}
\label{tab:scenario}
\footnotesize
\begin{tabular}{@{}
lp{4.1cm}p{2.2cm}p{4.3cm}p{4.6cm}@{}}
\toprule
Step
& \raggedright Operational change
& \raggedright Event source
& \raggedright Reaction of the proposed system
& \raggedright Effect on risk
\tabularnewline
\midrule

$t_0$
& \raggedright MNO~2 is registered as a
roaming partner: its DEA becomes a peer
of MNO~1's DEA, its SGW is added to the S8
whitelist, and a temporary test peer is
set up for interoperability testing
& \raggedright Management system
(node provisioned)
& \raggedright Discovery, scanning,
and compliance on MNO~1's DEA and SGW
only; partner nodes are represented by
$x_P$ and not probed
& \raggedright New inter-operator
S6a and S8 edges; MNO~1's DEA is
checked for whether it screens the new partner
\tabularnewline

$t_1$
& \raggedright Category-1 screening
is relaxed on MNO~1's DEA during
interoperability testing (FI-04),
under a change ticket
& \raggedright Management system
(configuration change)
& \raggedright Scanning and compliance
at the DEA only; the derived deviation
triggers the risk update alone
& \raggedright The border edge from
$x_P$ becomes traversable;
$\mathcal{I}(x_P)$ grows to the DEA,
DRA, HSS, MME, and PCRF,
and $x_P$ enters the top~3
\tabularnewline

$t_2$
& \raggedright A vulnerability on
MNO~1's HSS host is added to the
KEV catalogue
& \raggedright External knowledge
& \raggedright Risk update only; no probes
& \raggedright The HSS local risk
increases and crosses $\tau_R$,
making it a high-risk source node.
Its blast-radius score is updated,
together with those of upstream
nodes whose impact sets include
the HSS
\tabularnewline

$t_3$
& \raggedright Outside the ticket,
MNO~1's S8 filter is opened to GTP
from any peer (FI-06)
& \raggedright None (silent)
& \raggedright Nothing until
the next periodic sweep
& \raggedright The S8 deviation
appears only after the sweep
\tabularnewline

$t_4$
& \raggedright Category-1 screening
is restored and the ticket is closed
& \raggedright Management system
(configuration change)
& \raggedright Scanning and compliance
at the DEA only
& \raggedright The Diameter border
coupling is restored. However, the
unreported S8 filtering deviation
remains undetected until the next
periodic sweep, so overall interconnect
exposure may remain elevated
\tabularnewline

$t_5$
& \raggedright The temporary test
peer is decommissioned
& \raggedright Management system
(node decommissioned)
& \raggedright Risk update only; no probes
& \raggedright Edges through
the test peer disappear
\tabularnewline

\bottomrule
\end{tabular}
\end{table*}

\bibliographystyle{IEEEtran}
\bibliography{references}

\end{document}